\documentclass[letterpaper,12pt]{article}
\usepackage[utf8]{inputenc}
\usepackage{lipsum}
\usepackage[margin=0.7in]{geometry}
\usepackage{mathptmx}
\usepackage{xfrac}
\usepackage{graphicx}
\usepackage{float}
\usepackage{booktabs}
\usepackage{subcaption} 
\usepackage{wrapfig}
\usepackage{amsmath}
\usepackage{amssymb}
\usepackage{epstopdf}
\usepackage{setspace}
\usepackage{mathtools, nccmath}
\usepackage{fancyhdr}
\usepackage[
    style=numeric-comp,
    bibstyle=phys,
   articletitle=true,
    biblabel=brackets,
    backend=biber,eprint=true,sorting=none
]{biblatex}
\usepackage{hyperref}
\hypersetup{
  colorlinks = true,
            allcolors  = red,
            citecolor  = blue}
\usepackage[compact]{titlesec}
    \titlespacing{\section}{0pt}{1ex}{1ex}
    \titlespacing{\subsection}{0pt}{1ex}{0ex}
    \titlespacing{\subsubsection}{0pt}{0.5ex}{0ex}

\DeclareUnicodeCharacter{0327}{,}

\title{Error Propagation in VQLS-Based Time Stepping for Nonlinear Differential Equations}
\author{Narasimha Reddy Gosala \footnote{narasimha.gosala@uleth.ca} \\ \textit{{\small Department of Physics and Astronomy, University of Lethbridge,  4401 University Drive, Lethbridge T1K 3M4.}}}
\date{}

\begin{document}
\maketitle

\begin{abstract}
Quantum linear solvers are being explored as subroutines
for solving differential equations. When used repeatedly
in a time-stepping procedure, however, their performance
depends on how local solve errors propagate through the
numerical update. In this work, we investigate error
propagation in a Variational Quantum Linear Solver (VQLS)
based time-stepping approach using linear and nonlinear
pendulum benchmarks. Our noiseless simulations show that
trajectory accuracy depends jointly on the numerical
parameters, variational settings and error propagation
properties of the discretization. Neither deeper ansatz
circuits nor local cost functions provide a uniform
improvement. We derive a one-step error decomposition and
an accumulated error bound that does not require the
classical reference trajectory. The results highlight the
importance of considering both local linear-system accuracy
and the stability of the underlying numerical scheme when
assessing VQLS-based time stepping.
\end{abstract}

\section{Introduction}
\label{sec:introduction}

Differential equations appear throughout physics and applied
mathematics. In most practical problems, they are solved
numerically, either by discretizing the full problem into
a large algebraic system or by advancing the solution through
a sequence of time steps. Since linear systems often appear
in these procedures, quantum linear-system algorithms have
attracted attention as possible subroutines for numerical
simulation \cite{HHL,HHL1,qlsa,Costa}. These algorithms generally
prepare a quantum state proportional to the solution of
$A\mathbf{x}=\mathbf{b}$ rather than returning the solution
vector component by component. Quantum linear-system algorithms have subsequently been used to develop quantum approaches for solving linear ordinary and partial differential equations
\cite{Berry2014,Berry2017,Costa2019}.

Fault-tolerant implementations of quantum linear-system
algorithms are beyond the capabilities of current near-term
quantum devices for practically relevant problem sizes.
This has motivated hybrid approaches such as the Variational
Quantum Linear Solver (VQLS), in which a parameterized quantum
circuit prepares a trial solution and a classical optimizer
updates the circuit parameters to minimize a suitable cost
function \cite{VarAlg,vqls}. The performance of VQLS depends
on several factors, including the ansatz, cost function,
optimizer and conditioning of the linear system \cite{Xu2019,Turati2024}.

When VQLS is used inside a time-stepping procedure, the
problem is different from solving an isolated linear system.
The reconstructed solution from one step is used to construct
the right-hand side of the next. Consequently, the accuracy
of the resulting trajectory depends not only on the individual
VQLS solves but also on how their errors are propagated through
the underlying numerical update.

For nonlinear differential equations, several approaches
have been considered to incorporate quantum linear solvers
into the numerical solution procedure\cite{NLODEQC,Xue2021,Lubasch2019,Liu2020}. These include Carleman
linearization \cite{Krovi,carleman}, Koopman-type
formulations and linear embedding methods
\cite{Joseph2020,Engel2021,Koopman}, iterative linearization
\cite{Xue2021}, and auxiliary-variable linearization (AVL) formulations \cite{vqlslorenz}. These approaches differ in how the nonlinear
terms are represented and how the resulting linear systems
are constructed. 

Variational quantum approaches have previously been applied
to time-dependent differential equations through implicit
time-stepping schemes, finite-element formulations and
auxiliary-variable methods
\cite{Leong2022,Trahan2023,vqlslorenz}.
Here, rather than introducing a new quantum solver, we focus
on how errors introduced by successive VQLS solves affect
the accuracy of the resulting trajectory.

We consider the linear and nonlinear pendulum as benchmark
systems. The linear pendulum provides a baseline with linear
previous-step dependence, while the nonlinear pendulum
introduces a state-dependent contribution through the term
$\sin x_n$. Using these systems, we examine the effects of
the time-step size, frequency parameter, ansatz depth and
cost-function choice on trajectory accuracy, residual error
and optimization effort. In particular, we compare the
normalized global and local VQLS cost functions within each
benchmark.

The numerical results show that the performance of VQLS-based
time stepping is not controlled by a single parameter or
diagnostic. Neither increasing the ansatz depth nor using the
local cost function gives a uniform improvement across the
parameter regimes studied here. In the linear pendulum,
particularly large absolute trajectory errors arise from the
amplification of local solve errors through the forward Euler
update. This demonstrates the importance of distinguishing
the conditioning of an individual linear system from the
stability properties of the underlying time discretization.
In the nonlinear pendulum, the propagation of inherited
errors becomes state-dependent through the nonlinear
contribution to the right-hand side.

To understand these results, we derive a one-step perturbation
relation that separates the inherited right-hand-side error
from the error introduced by the current VQLS solve. We
further construct an upper bound on the accumulated trajectory
error using the residual history and the Lipschitz constant
of the numerical update, without requiring the classical
reference trajectory. The numerical comparisons show that
this estimate closely follows the actual error in the
large-error linear regime, while it can become considerably
more conservative for the nonlinear system.

The objective of this work is not to establish quantum
advantage for solving differential equations. Rather, we aim
to identify the factors that determine the reliability of
VQLS when used repeatedly as a local solver in a time-stepping
procedure and to examine how the resulting trajectory errors
can be assessed.

The paper is organized as follows. In Sec. \ref{sec:vqlsprocedure},
we describe the VQLS-based time-stepping framework.
Sec. \ref{sec:systems} introduces the benchmark systems,
followed by the numerical results in Sec.~\ref{sec:results}.
In Sec.~\ref{sec:discussion}, we analyze the error propagation,
construct the accumulated error bound and discuss the
limitations of the present study. Finally,
we summarize our conclusions in Sec.~\ref{sec:conclusion}.

%--------------------------------------------------------
\section{VQLS-based time-stepping framework}
\label{sec:vqlsprocedure}

We describe the time-stepping formulation, the VQLS cost
functions and the numerical implementation used in the
present study.

\subsection{AVL-based VQLS time stepping}

Consider a system of first-order ordinary differential
equations,
\begin{equation}
    \frac{d\mathbf{x}(t)}{dt}
    =\mathbf{f}(\mathbf{x}(t),t),
\end{equation}
where $\mathbf{x}(t)\in\mathbb{R}^d$. Higher-order
differential equations can be brought into this form by
introducing additional variables. Discretizing time as $t_n=nh$, where $h$ is the time-step
size, the forward Euler update is given by
\begin{equation}
    \mathbf{x}_{n+1}-\mathbf{x}_n
    =h\ \mathbf{f}(\mathbf{x}_n,t_n).
    \label{eq:euler_update}
\end{equation}

In this work, we use the auxiliary-variable linearization
(AVL) formulation introduced in Ref.~\cite{vqlslorenz}.
The nonlinear terms are evaluated using the previous-step
solution and represented by auxiliary variables. The
resulting update is written as an augmented linear system,
\begin{equation}
    A_n\mathbf{u}_{n+1}=\mathbf{b}_n,
    \label{eq:avl_linear_system}
\end{equation}
where $\mathbf{u}_{n+1}$ contains the variables needed to
construct the numerical update. For the benchmark systems
considered here, it contains both previous-step and
next-step variables, together with the auxiliary quantities
in the nonlinear case.

In VQLS, the right-hand-side vector is encoded as a
normalized quantum state, and a parameterized quantum
circuit prepares the trial solution,
\begin{equation}
    |u(\boldsymbol{\theta})\rangle
    =U(\boldsymbol{\theta})|0\rangle^{\otimes n_q},
\end{equation}
where $n_q$ is the number of qubits. The variational
parameters are optimized such that
\begin{equation}
    A_n|u(\boldsymbol{\theta})\rangle
    \propto |b_n\rangle.
\end{equation}

In the VQLS time-stepping procedure, the right-hand side
is constructed from the reconstructed approximate solution
$\tilde{\mathbf{x}}_n$, rather than from the classical
reference solution $\mathbf{x}_n$. Denoting this
right-hand-side vector by $\tilde{\mathbf{b}}_n$, the
corresponding input state is
\begin{equation}
    |\tilde b_n\rangle
    =
    \frac{\tilde{\mathbf{b}}_n}
    {\|\tilde{\mathbf{b}}_n\|_2}.
\end{equation}
The VQLS output is then reconstructed and rescaled to
obtain $\tilde{\mathbf{u}}_{n+1}$, from which the physical
variables $\tilde{\mathbf{x}}_{n+1}$ are extracted.

The complete time-stepping procedure can therefore be
represented schematically as
\begin{equation}
    \tilde{\mathbf{x}}_n
    \longrightarrow
    \tilde{\mathbf{b}}_n
    \xrightarrow{\mathrm{VQLS}}
    \tilde{\mathbf{u}}_{n+1}
    \longrightarrow
    \tilde{\mathbf{x}}_{n+1}
    \longrightarrow
    \tilde{\mathbf{b}}_{n+1}.
    \label{eq:vqls_time_stepping_loop}
\end{equation}

%------------------------------------------------------
\subsection{Cost functions}
\label{sec:cost_functions}

We consider two normalized VQLS cost functions: a global
projector cost and a local cost \cite{vqls}. The choice between global and local cost functions is partly motivated by their different trainability properties in parameterized quantum circuits \cite{McClean2018,Cerezo2020}. Here, we investigate whether these differences translate into improved trajectory accuracy or reduced optimization effort when VQLS is used repeatedly. For simplicity, the time-step index is suppressed in the following expressions, and $|b\rangle$ denotes the normalized right-hand-side state.

The normalized global cost function is defined as
\begin{equation}
    C_G(\boldsymbol{\theta})
    =
    \frac{
    \langle u(\boldsymbol{\theta})|H_G|
    u(\boldsymbol{\theta})\rangle
    }{
    \langle u(\boldsymbol{\theta})|H_D|
    u(\boldsymbol{\theta})\rangle
    },
    \label{eq:global_cost}
\end{equation}
where
\begin{equation}
    H_G=A^{\dagger}(I-|b\rangle\langle b|)A,
    \qquad
    H_D=A^{\dagger}A.
\end{equation}
Equivalently, the global cost can be written as
\begin{equation}
    C_G(\boldsymbol{\theta})
    =
    1-
    \frac{
    |\langle b|A|u(\boldsymbol{\theta})\rangle|^2
    }{
    \langle u(\boldsymbol{\theta})|A^{\dagger}A|
    u(\boldsymbol{\theta})\rangle
    }.
\end{equation}
The normalization ensures that the cost measures the
alignment between $A|u(\boldsymbol{\theta})\rangle$ and
$|b\rangle$, independently of the norm of
$A|u(\boldsymbol{\theta})\rangle$.

For the local cost, let $U_b$ denote a unitary that prepares
the right-hand-side state,
\begin{equation}
    |b\rangle=U_b|0\rangle^{\otimes n_q}.
\end{equation}
The global projector can then be expressed as
\begin{equation}
    |b\rangle\langle b|
    =
    U_b\left(|0\rangle\langle0|\right)^{\otimes n_q}
    U_b^\dagger.
\end{equation}
Replacing the full projector with an average of single-qubit
projectors,
\begin{equation}
    P_L=
    \frac{1}{n_q}
    \sum_{j=1}^{n_q}
    |0\rangle\langle0|_j\otimes I_{\bar{j}},
\end{equation}
where $I_{\bar{j}}$ denotes the identity operator on all
qubits except the $j^{\rm th}$ qubit, gives the local cost
Hamiltonian
\begin{equation}
    H_L=A^\dagger
    \left(I-U_bP_LU_b^\dagger\right)A.
\end{equation}
The normalized local cost is therefore
\begin{equation}
    C_L(\boldsymbol{\theta})
    =
    \frac{
    \langle u(\boldsymbol{\theta})|H_L|
    u(\boldsymbol{\theta})\rangle
    }{
    \langle u(\boldsymbol{\theta})|H_D|
    u(\boldsymbol{\theta})\rangle
    }.
    \label{eq:local_cost}
\end{equation}

For the exact cost operators, the two normalized cost
functions satisfy
\begin{equation}
    0\leq C_L(\boldsymbol{\theta})
    \leq C_G(\boldsymbol{\theta})
    \leq n_q C_L(\boldsymbol{\theta}).
    \label{eq:cost_relation}
\end{equation}
Both costs vanish when the trial state satisfies
$A|u(\boldsymbol{\theta})\rangle\propto|b\rangle$.
However, their numerical values need not coincide away
from the exact solution.

%----------------------------------------------
\subsection{Ansatz and numerical implementation}
\label{sec:ansatz}

The ansatz used in the simulations is a hardware-efficient
$N$-local circuit constructed from $R_y$ rotation gates
and CNOT entangling gates. We use $r=1,2,3$ repetitions
(referred to as $\mathrm{reps}$ in the numerical results),
with each repetition consisting of a rotation layer
followed by an entangling layer. An additional rotation
layer is applied at the end of the circuit. The total
number of variational parameters is therefore
\begin{equation}
    N_{\theta}=n_q(r+1),
\end{equation}
where $n_q$ is the number of qubits.

For the two-qubit linear pendulum, we use a linear
entanglement pattern, which coincides with the circular
pattern for the implemented two-qubit circuit. For the
three-qubit nonlinear pendulum, we use circular entanglement.
The corresponding numbers of variational parameters are
$4,6,8$ for the linear system and $6,9,12$ for the nonlinear
system.

The cost operators introduced in Sec.~\ref{sec:cost_functions}
are decomposed into weighted sums of Pauli strings,
\begin{equation}
    H=\sum_{\alpha}c_{\alpha}P_{\alpha},
    \qquad
    P_{\alpha}\in\{I,X,Y,Z\}^{\otimes n_q}.
\end{equation}
The decomposition and simplification of the Pauli operators
are performed using an absolute tolerance of $10^{-13}$
and zero relative tolerance. The cost operators are
symmetrized to ensure Hermiticity before the final Pauli
decomposition.

The accuracy of the resulting operators is checked against
the corresponding dense-matrix representations. Across
the parameter scans, the maximum discrepancy in the
matrix 2-norm is approximately $3.3\times10^{-13}$ for
the numerator operators and $1.6\times10^{-15}$ for
the denominator operators.

All expectation-value calculations are performed using
Qiskit Aer's EstimatorV2 primitive in a noiseless simulation
setting. The classical optimization is performed using COBYLA,
with a maximum budget of 500 function evaluations and a
tolerance setting of $10^{-10}$ for the linear pendulum.
For the nonlinear pendulum, the corresponding values are
700 and $10^{-8}$, respectively.

At the first time step, the variational parameters are
initialized randomly from the uniform distribution
$[0,2\pi)$ using a fixed random seed. At subsequent time
steps, the optimized parameters from the previous step
are used to initialize the optimization,
\begin{equation}
    \boldsymbol{\theta}_{n}^{\mathrm{init}}
    =
    \boldsymbol{\theta}_{n-1}^{\mathrm{opt}},
    \qquad n\geq 1.
\end{equation}

After optimization, the normalized solution vector
$\hat{\mathbf{u}}_{n+1}$ is obtained from the statevector
of the optimized circuit. Since the solution of the
linear system is not necessarily normalized, we reconstruct
it by introducing a scaling factor $c_n$. For the
real-valued systems considered here, this factor is
obtained by minimizing
\begin{equation}
    \left\|
    c_n A_n\hat{\mathbf{u}}_{n+1}
    -\tilde{\mathbf{b}}_n
    \right\|_2^2,
\end{equation}
which gives
\begin{equation}
    c_n=
    \frac{
    \tilde{\mathbf{b}}_n^T
    A_n\hat{\mathbf{u}}_{n+1}
    }{
    \left(A_n\hat{\mathbf{u}}_{n+1}\right)^T
    \left(A_n\hat{\mathbf{u}}_{n+1}\right)
    }.
    \label{eq:solution_scaling}
\end{equation}
The reconstructed solution is therefore
\begin{equation}
    \tilde{\mathbf{u}}_{n+1}
    =
    \operatorname{Re}
    \left(c_n\hat{\mathbf{u}}_{n+1}\right).
\end{equation}
The physical variables are extracted from this vector
and used to construct the right-hand side for the next
time step.

\begin{table}[htbp]
    \centering
    \caption{Numerical parameters used in the VQLS
    simulations of the linear and nonlinear pendulum.}
    \label{tab:numerical_parameters}
    \begin{tabular}{lcc}
        \toprule
        Parameter & Linear & Nonlinear \\
        \midrule
        Number of qubits & 2 & 3 \\
        Ansatz repetitions & $1,2,3$ & $1,2,3$ \\
        Time-step size $h$ & \multicolumn{2}{c}{$0.001,0.01,0.1$} \\
        Frequency $\omega$ & \multicolumn{2}{c}{$0.5,1,3,5$} \\
        Initial displacement $x_0$ & 1 & 1 \\
        Initial velocity $y_0$ & 0 & 0 \\
        Number of Euler updates & 99 & 99 \\
        Optimizer & COBYLA & COBYLA \\
        Maximum function evaluations & 500 & 700 \\
        Optimizer tolerance setting & $10^{-10}$ & $10^{-8}$ \\
        Pauli decomposition tolerance & $10^{-13}$ & $10^{-13}$ \\
        Random seed & 1 & 1 \\
        Cost function & \multicolumn{2}{c}{Global, Local} \\
        \bottomrule
    \end{tabular}
\end{table}

The numerical parameters are summarized in
Table~\ref{tab:numerical_parameters}. All simulations
use 100 time points, including the initial condition,
corresponding to 99 Euler updates. Consequently, the
total evolution time varies with the step size $h$.

For comparison, the classical reference trajectories
are obtained by solving the same discretized linear
systems using a classical linear-system solver. The
reported trajectory errors therefore quantify the
deviation from the chosen Euler update rather than
from the exact solution of the continuous differential
equation.

%-------------------------------------------------
\subsection{Diagnostics and performance metrics}
\label{sec:diagnostics}

We assess the VQLS time-stepping procedure using diagnostics
for trajectory accuracy, local linear-system accuracy,
conditioning and optimization effort. Let $N_t$ denote
the total number of Euler updates, so that the trajectory
contains $N_t+1$ time points, including the initial condition.

The displacement error at time step $n$ is defined as
\begin{equation}
    \epsilon_{\mathrm{traj}}(n)
    =
    |\tilde{x}_n-x_n|,
    \label{eq:trajectory_error}
\end{equation}
where $\tilde{x}_n$ and $x_n$ are the VQLS and classical
Euler displacements, respectively. The maximum trajectory
error is given by
\begin{equation}
    \epsilon_{\mathrm{traj}}^{\max}
    =
    \max_{0\leq n\leq N_t}
    \epsilon_{\mathrm{traj}}(n).
    \label{eq:max_trajectory_error}
\end{equation}

Since the amplitude of the reference trajectory can vary
considerably across the parameter scan, we also define the normalized versions of above quantities as 
\begin{equation}
\epsilon_{\mathrm{traj,norm}}
    =
    \frac{
    \epsilon_{\mathrm{traj}}
    }{
    \displaystyle\max_{0\leq n\leq N_t}|x_n|
    }, \qquad
    \epsilon_{\mathrm{traj,norm}}^{\max}
    =
    \frac{
    \epsilon_{\mathrm{traj}}^{\max}
    }{
    \displaystyle\max_{0\leq n\leq N_t}|x_n|
    }.
    \label{eq:normalized_trajectory_error}
\end{equation}
Normalizing by the maximum reference amplitude avoids
divisions by small instantaneous displacements near
the zero crossings of the trajectory.

The residual vector of the reconstructed VQLS solution
at step $n$ is
\begin{equation}
    \mathbf{r}_n
    =
    A_n\tilde{\mathbf{u}}_{n+1}
    -\tilde{\mathbf{b}}_n,
    \label{eq:residual_vector}
\end{equation}
where $\tilde{\mathbf{b}}_n$ is the right-hand side
constructed from the previous VQLS solution. The
absolute and relative residual errors are defined as
\begin{equation}
    \epsilon_r(n)=\|\mathbf{r}_n\|_2,
    \qquad
    \epsilon_{r,\mathrm{rel}}(n)
    =
    \frac{\|\mathbf{r}_n\|_2}
    {\|\tilde{\mathbf{b}}_n\|_2}.
    \label{eq:relative_residual}
\end{equation}

The RMS and maximum absolute residual errors are
given by
\begin{equation}
    \epsilon_r^{\mathrm{RMS}}
    =
    \sqrt{
    \frac{1}{N_t}
    \sum_{n=0}^{N_t-1}\epsilon_r^2(n)
    },
    \qquad
    \epsilon_r^{\max}
    =
    \max_{0\leq n<N_t}\epsilon_r(n).
\end{equation}

Similarly, the RMS and maximum relative residual errors
are defined as
\begin{equation}
    \epsilon_{r,\mathrm{rel}}^{\mathrm{RMS}}
    =
    \sqrt{
    \frac{1}{N_t}
    \sum_{n=0}^{N_t-1}
    \epsilon_{r,\mathrm{rel}}^2(n)
    },
    \qquad
    \epsilon_{r,\mathrm{rel}}^{\max}
    =
    \max_{0\leq n<N_t}
    \epsilon_{r,\mathrm{rel}}(n).
    \label{eq:relative_residual_metrics}
\end{equation}
The RMS residual characterizes the typical scale of
the local residuals, while the maximum residual
identifies the largest residual encountered during
a simulation.

We also consider the error in both physical variables
using the scaled phase-space representation
$\mathbf{s}_n=(x_n,y_n/\omega)^T$. The corresponding
phase-space error is
\begin{equation}
    E_n^{\mathrm{ps}}
    =
    \|\tilde{\mathbf{s}}_n-\mathbf{s}_n\|_2
    =
    \sqrt{
    (\tilde{x}_n-x_n)^2
    +
    \frac{(\tilde{y}_n-y_n)^2}{\omega^2}
    }.
    \label{eq:phase_space_error}
\end{equation}
This quantity is used in the analysis of error propagation
in Sec.~\ref{sec:discussion}.

The optimized cost value at each time step is recorded as
\begin{equation}
    C_n=C(\boldsymbol{\theta}_n^{\mathrm{opt}}).
\end{equation}
The optimization effort is measured by the mean number
of cost-function evaluations per Euler update,
\begin{equation}
    \bar{I}
    =
    \frac{1}{N_t}
    \sum_{n=0}^{N_t-1} I_n,
    \label{eq:mean_function_evaluations}
\end{equation}
where $I_n$ denotes the number of evaluations required
by the classical optimizer at step $n$.

Finally, the conditioning of the discretized linear
system is characterized by the 2-norm condition number,
\begin{equation}
    \kappa_2(A_n)
    =
    \|A_n\|_2\|A_n^{-1}\|_2
    =
    \frac{\sigma_{\max}(A_n)}
    {\sigma_{\min}(A_n)}.
    \label{eq:condition_number}
\end{equation}
For the benchmark systems considered here, the matrices
are independent of the instantaneous solution and are
fixed once the numerical parameters $h$ and $\omega$
are specified.

%-----------------------------------------------------------
\section{Benchmark dynamical systems}
\label{sec:systems}

We consider two benchmark systems: the linear and nonlinear
pendulum. Both systems are discretized using the forward
Euler method. The corresponding augmented linear systems
are constructed as described below, together with their
conditioning properties.

\subsection{Linear pendulum}
\label{sec:linear_pendulum}

The first benchmark system is the linear pendulum, or
equivalently the harmonic oscillator. Its equation of
motion in dimensionless units is
\begin{equation}
    \ddot{x}=-\omega^2x.
\end{equation}
Introducing the angular velocity $y=\dot{x}$, the equation
can be written as a system of first-order differential
equations,
\begin{equation}
    \dot{x}=y,
    \qquad
    \dot{y}=-\omega^2x,
\end{equation}
where $\omega$ is the natural angular frequency of the
oscillator.

Using forward Euler discretization with step size $h$,
we obtain
\begin{align}
    x_{n+1}-x_n-hy_n &=0,\\
    y_{n+1}-y_n+h\omega^2x_n &=0.
\end{align}
These equations can be written as an augmented linear
system,
\begin{equation}
    A_L\mathbf{u}_{n+1}=\mathbf{b}_n,
\end{equation}
where
\begin{equation}
    A_L=
    \begin{pmatrix}
        1&0&0&0\\
        0&1&0&0\\
        -1&-h&1&0\\
        h\omega^2&-1&0&1
    \end{pmatrix},
    \qquad
    \mathbf{u}_{n+1}=
    \begin{pmatrix}
        x_n\\
        y_n\\
        x_{n+1}\\
        y_{n+1}
    \end{pmatrix},
    \qquad
    \mathbf{b}_n=
    \begin{pmatrix}
        x_n\\
        y_n\\
        0\\
        0
    \end{pmatrix}.
    \label{eq:linear_augmented_system}
\end{equation}

The first two rows fix the previous-step variables, while
the remaining rows impose the Euler update equations.
The four-dimensional system is represented using two
qubits. After each VQLS solve, the reconstructed values
of $x_{n+1}$ and $y_{n+1}$ are used to construct the
right-hand side for the next step.

The matrix $A_L$ is fixed throughout the evolution and
depends only on $h$ and $\omega$. It can be expressed
in block form as
\begin{equation}
    A_L=
    \begin{pmatrix}
        I&0\\
        B_L&I
    \end{pmatrix},
    \qquad
    B_L=
    \begin{pmatrix}
        -1&-h\\
        h\omega^2&-1
    \end{pmatrix}.
\end{equation}
The 2-norm condition number of this block matrix is
\begin{equation}
    \kappa_2(A_L)
    =
    \left(
    \frac{\sqrt{s_L^2+4}+s_L}{2}
    \right)^2,
    \label{eq:linear_condition_general}
\end{equation}
where $s_L=\sigma_{\max}(B_L)$ is the largest singular
value of $B_L$. The derivation of this expression is
given in Appendix~\ref{app:conditioning}.

For fixed $\omega$, in the limit $h\rightarrow0$,
the matrix $C_L$ approaches $-I$, giving
\begin{equation}
    \lim_{h\rightarrow0}\kappa_2(A_L)
    =
    \left(\frac{\sqrt{5}+1}{2}\right)^2
    \approx2.618.
\end{equation}
The condition number therefore approaches a finite
value for small step sizes. More noticeable changes
occur as the parameter combination $h\omega^2$ becomes
large.

The condition number obtained here characterizes the
augmented linear system used in the VQLS implementation.
It does not, by itself, describe the stability of the
underlying time-stepping procedure.

%--------------------------------------------------
\subsection{Nonlinear pendulum}
\label{sec:nonlinear_pendulum}

The second benchmark system is the nonlinear pendulum,
governed by
\begin{equation}
    \ddot{x}=-\omega^2\sin x.
\end{equation}
Writing the equation in terms of first-order differential
equations gives
\begin{equation}
    \dot{x}=y,
    \qquad
    \dot{y}=-\omega^2\sin x,
\end{equation}
where $\omega$ corresponds to the natural angular
frequency in the small-amplitude limit.

Using forward Euler discretization, the update equations
are
\begin{align}
    x_{n+1}-x_n-hy_n &=0,\\
    y_{n+1}-y_n+h\omega^2\sin x_n &=0.
\end{align}
Following the AVL formulation, we introduce the auxiliary
variable
\begin{equation}
    z_n=\sin x_n,
\end{equation}
which is evaluated from the solution at the previous
time step. The update can then be expressed as an
augmented linear system,
\begin{equation}
    A_{\mathrm{NL}}^{(5)}
    \mathbf{u}_{n+1}^{(5)}
    =
    \mathbf{b}_n^{(5)},
\end{equation}
where
\begin{equation}
    A_{\mathrm{NL}}^{(5)}
    =
    \begin{pmatrix}
        1&0&0&0&0\\
        0&1&0&0&0\\
        -1&-h&1&0&0\\
        0&-1&0&1&h\omega^2\\
        0&0&0&0&1
    \end{pmatrix},
    \qquad
    \mathbf{u}_{n+1}^{(5)}
    =
    \begin{pmatrix}
        x_n\\
        y_n\\
        x_{n+1}\\
        y_{n+1}\\
        z_n
    \end{pmatrix},
    \qquad
    \mathbf{b}_n^{(5)}
    =
    \begin{pmatrix}
        x_n\\
        y_n\\
        0\\
        0\\
        z_n
    \end{pmatrix}.
    \label{eq:nonlinear_augmented_system}
\end{equation}

The first two rows fix the previous-step variables,
the next two rows impose the Euler update, and the
last row fixes the auxiliary variable $z_n$.

To represent the system using qubits, the five-dimensional
linear system is embedded in an eight-dimensional
Hilbert space by introducing three uncoupled identity
directions. The resulting system is
\begin{equation}
    A_{\mathrm{NL}}\mathbf{u}_{n+1}=\mathbf{b}_n,
\end{equation}
where
\begin{equation}
    A_{\mathrm{NL}}
    =
    A_{\mathrm{NL}}^{(5)}\oplus I_3,
    \qquad
    \mathbf{u}_{n+1}
    =
    \begin{pmatrix}
        \mathbf{u}_{n+1}^{(5)}\\
        \mathbf{0}_3
    \end{pmatrix},
    \qquad
    \mathbf{b}_n
    =
    \begin{pmatrix}
        \mathbf{b}_n^{(5)}\\
        \mathbf{0}_3
    \end{pmatrix}.
    \label{eq:nonlinear_padded_system}
\end{equation}
The padded system is represented using three qubits
without modifying the original Euler update equations.

In the VQLS time-stepping procedure, the auxiliary
variable is evaluated from the reconstructed displacement,
$\tilde{z}_n=\sin\tilde{x}_n$. Thus, the nonlinear
dependence on the previous-step solution enters through
the right-hand-side vector, while the matrix
$A_{\mathrm{NL}}$ remains fixed throughout the evolution.

To examine its conditioning, the nontrivial matrix
$A_{\mathrm{NL}}^{(5)}$ can be brought into block form
by reordering the variables as
$(x_n,y_n,z_n,x_{n+1},y_{n+1})^T$. The resulting matrix
has the form
\begin{equation}
    \bar{A}_{\mathrm{NL}}^{(5)}
    =
    \begin{pmatrix}
        I_3&0\\
        B_{\mathrm{NL}}&I_2
    \end{pmatrix},
    \qquad
    B_{\mathrm{NL}}
    =
    \begin{pmatrix}
        -1&-h&0\\
        0&-1&h\omega^2
    \end{pmatrix}.
\end{equation}
Since the reordering does not change the singular values,
the condition number can be obtained using the same
block-matrix argument as in the linear pendulum.

The 2-norm condition number of the padded matrix is
\begin{equation}
    \kappa_2(A_{\mathrm{NL}})
    =
    \left(
    \frac{\sqrt{s_{\mathrm{NL}}^2+4}
    +s_{\mathrm{NL}}}{2}
    \right)^2,
    \label{eq:nonlinear_condition_general}
\end{equation}
where $s_{\mathrm{NL}}=\sigma_{\max}(B_{\mathrm{NL}})$.
The identity directions introduced by the padding do
not change the condition number. The derivation is
given in Appendix~\ref{app:conditioning}.

For fixed $\omega$, in the limit $h\rightarrow0$,
we obtain
\begin{equation}
    \lim_{h\rightarrow0}\kappa_2(A_{\mathrm{NL}})
    =
    \left(\frac{\sqrt{5}+1}{2}\right)^2
    \approx2.618.
\end{equation}
Thus, both the linear and nonlinear augmented matrices
approach the same limiting condition number, although
their dependence on $h$ and $\omega$ differs for
finite step sizes.

%----------------------------------------------------
\section{Results and analysis}
\label{sec:results}

We present the numerical results for VQLS-based time stepping
applied to the linear and nonlinear pendulum systems introduced
in Sec. \ref{sec:systems}. For each system, the VQLS trajectory
is compared with a classical reference trajectory obtained using
the same forward Euler discretization. The reported trajectory
errors therefore measure the accumulated errors introduced by
the VQLS solves and reconstruction, rather than the discretization error of the Euler method itself.

The numerical calculations are performed for
$h=0.001,\,0.01,\,0.1$, $\omega=0.5,\,1,\,3,\,5$, and
three ansatz depths ($r=1,\,2,\,3$), using both the normalized global and local cost functions. In all simulations, we use
the initial conditions $x_0=1$ and $y_0=0$, and perform
$99$ successive Euler updates.

Since the number of time steps is kept fixed, simulations
with different values of $h$ cover different physical time
intervals. The comparison therefore examines the performance
of VQLS over the same number of successive solves, rather than
the convergence of the time-stepping method at a fixed final
time.

%-------------------------------------------
\subsection{Linear pendulum: Baseline VQLS time-stepping behavior}
\label{sec:linear_results}

We first consider the linear pendulum as a baseline for
investigating error accumulation in repeated VQLS solves.
Since the previous-step dependence is linear, the errors
introduced by the variational solver are propagated through
a linear update rule.

\begin{figure}[htbp]
    \centering
    \includegraphics[width=\linewidth]
    {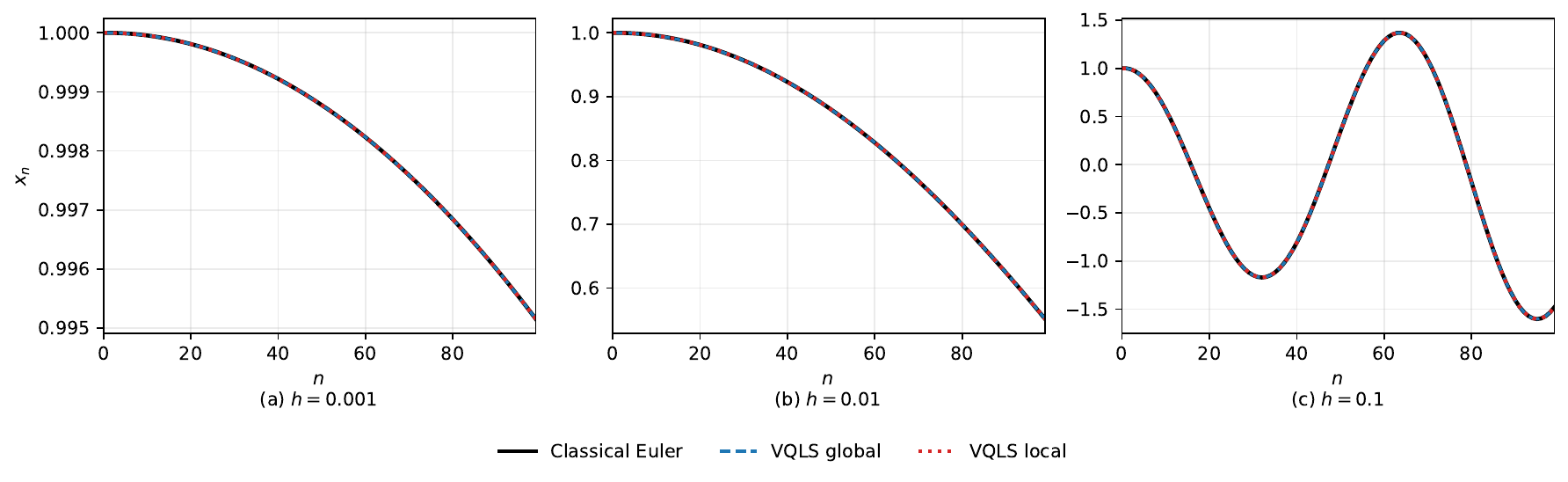}
    \caption{Comparison of classical Euler and VQLS
    trajectories for the linear pendulum at $\omega=1$
    and $r=2$. The step sizes in panels (a), (b), and (c)
    are $h=0.001$, $0.01$, and $0.1$, corresponding to
    final times of $0.099$, $0.99$, and $9.9$,
    respectively. All cases contain $99$ successive
    Euler updates.}
    \label{fig:linpendtraj}
\end{figure}

Figure \ref{fig:linpendtraj} compares the classical Euler
trajectory with the VQLS trajectories obtained using the
global and local cost functions for three values of $h$,
with $\omega=1$ and $r=2$. Both cost functions reproduce
the corresponding classical trajectories closely over
the $99$ successive updates, with maximum trajectory
errors ranging from $O(10^{-7})$ to $O(10^{-5})$.

\begin{figure}[h]
    \centering
    \includegraphics[width=0.9\linewidth]
    {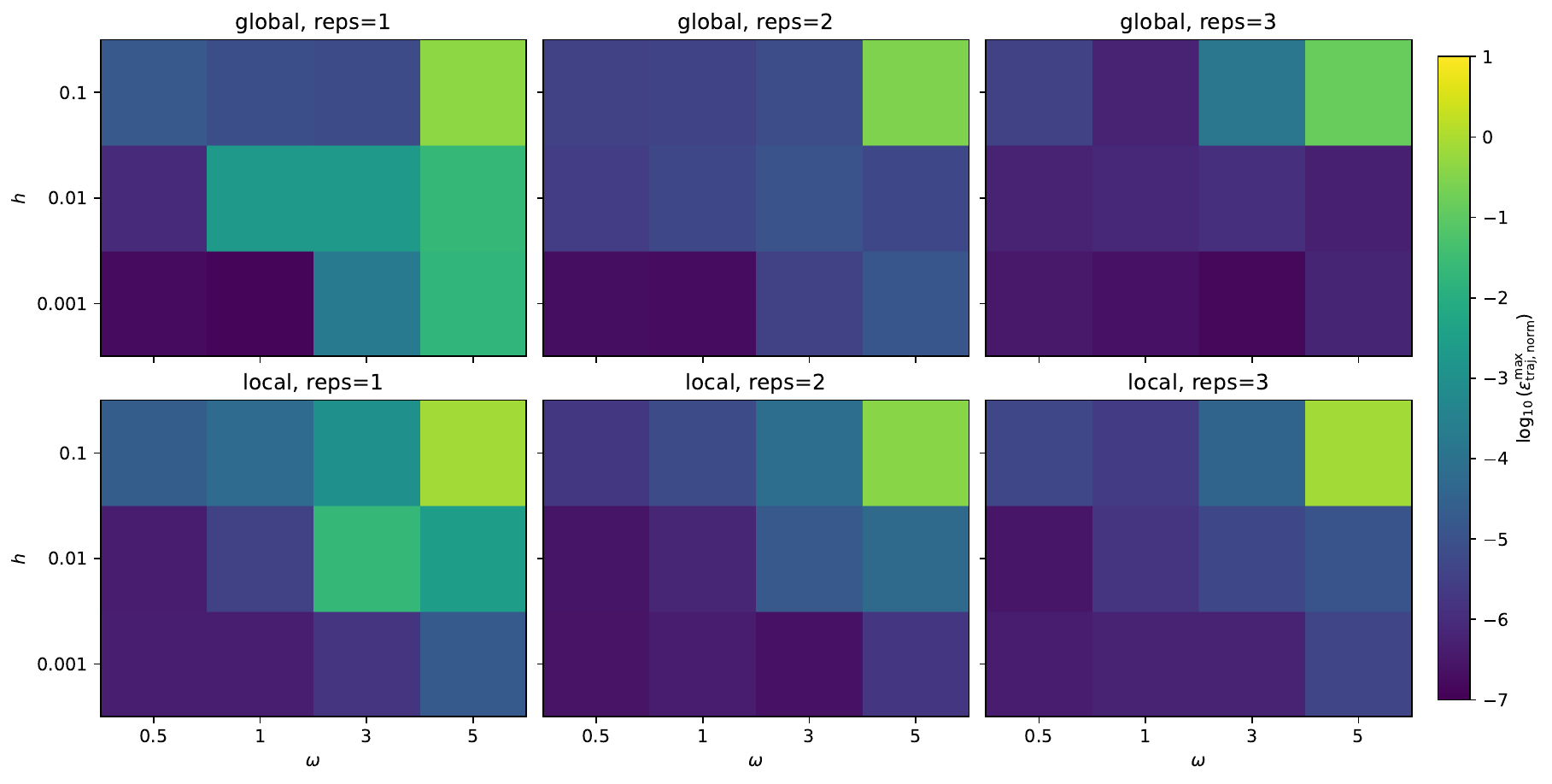}
    \caption{Normalized maximum trajectory error for
    the linear pendulum over the full parameter scan.
    Rows correspond to the global and local cost
    functions, and columns correspond to the number
    of ansatz repetitions. All panels use a common
    logarithmic color scale.}
    \label{fig:linpendtrajerr}
\end{figure}

Although the trajectories agree well in all three cases,
the physical evolution intervals are different. The
increase in oscillation amplitude observed for $h=0.1$
is also present in the classical Euler solution and
therefore should not be attributed to the VQLS solver.

Figure \ref{fig:linpendtrajerr} shows the normalized
maximum trajectory error over the full parameter scan.
The normalization accounts for differences in the
amplitude of the classical Euler trajectories, which
become particularly large for certain combinations
of $h$ and $\omega$.

The trajectory errors generally remain small for
smaller values of $h$ and $\omega$, although the
dependence on these parameters is not strictly
monotonic. This is consistent with the structure of
the discretized matrix, where the combination
$h\omega^2$ affects its conditioning. Since the
number of Euler updates is fixed, these results
describe error accumulation over the same number
of VQLS solves rather than over the same physical
time interval.

Increasing the ansatz depth improves the trajectory
accuracy in several parameter regimes. For example,
for the global cost at $h=0.01$ and $\omega=5$,
the normalized error decreases from approximately
$2.1\times10^{-2}$ to $5.0\times10^{-7}$ as the
number of repetitions is increased from one to three.
However, such an improvement is not observed uniformly
across the parameter grid.

A notable exception to the general error range is
the case $h=0.1$ and $\omega=5$. For this parameter
combination, the absolute trajectory errors reach
$O(10^4)$, while the normalized errors range from
approximately $0.14$ to $0.80$. The large absolute
errors are partly associated with the amplitude
growth of the classical Euler trajectory. Nevertheless,
the errors remain substantial even after normalization.
We examine this particular case in more detail below.

\begin{figure}[htbp]
    \centering
    \includegraphics[width=0.9\linewidth]
    {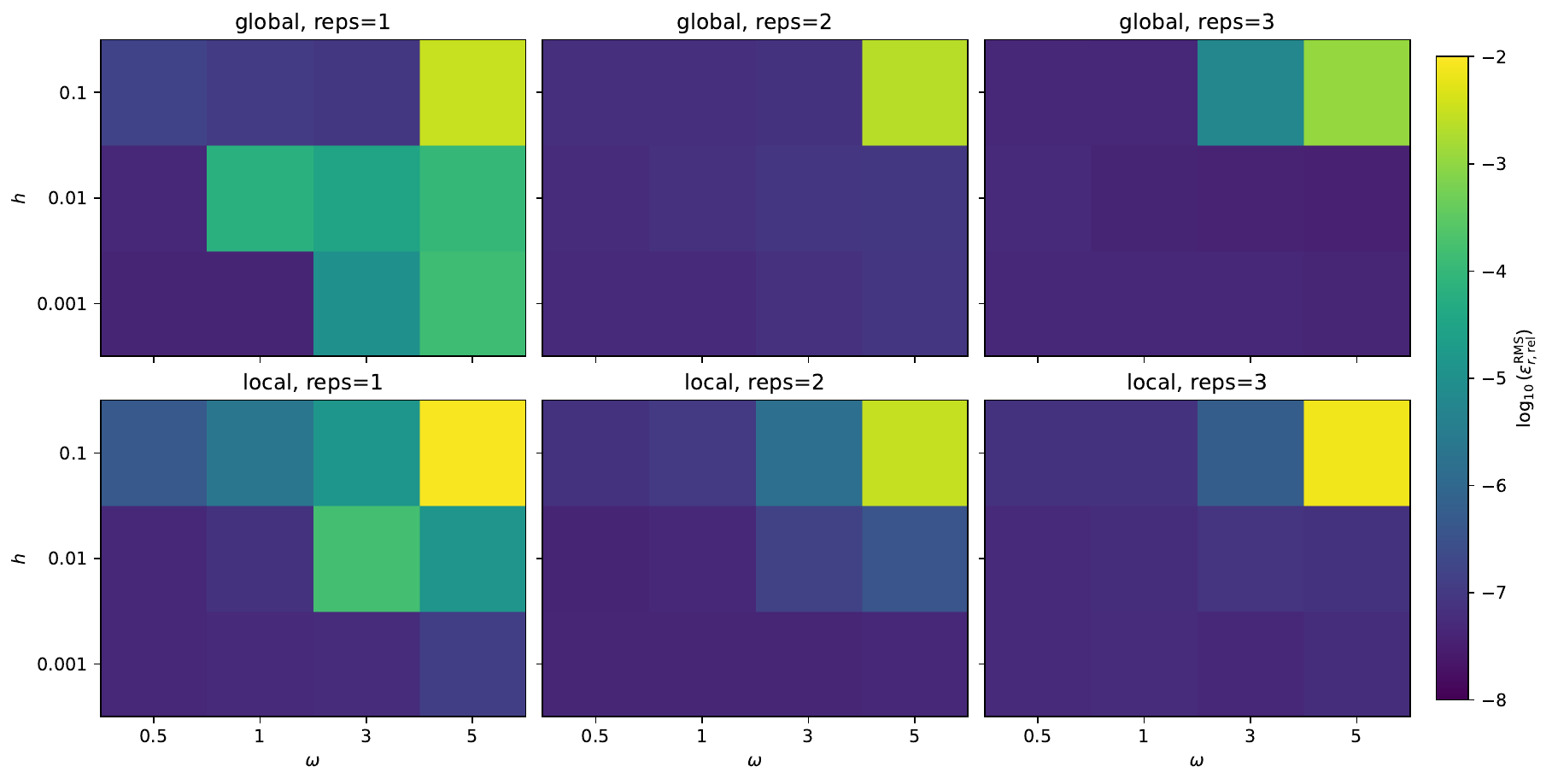}
    \caption{RMS relative residual for the linear
    pendulum over the full parameter scan. Rows
    correspond to the global and local cost functions,
    and columns correspond to the number of ansatz
    repetitions. All panels use a common logarithmic
    color scale.}
    \label{fig:linpendrmsreserr}
\end{figure}

Figure \ref{fig:linpendrmsreserr} shows the RMS relative
residual over the same parameter scan. The use of
relative residuals accounts for the changing magnitude
of the right-hand side during the time evolution,
particularly in regimes where the Euler trajectory
exhibits significant amplitude growth.

The residuals remain small over most of the parameter
grid, with the largest values occurring at $h=0.1$
and $\omega=5$. Increasing the ansatz depth reduces
the residual in several parameter regimes, although
the improvement is not uniform. The broad trends
are similar to those observed in
Fig. \ref{fig:linpendtrajerr}.

An interesting observation is that, even for
$h=0.1$ and $\omega=5$, the RMS relative residual
remains below $10^{-2}$ for both cost functions
and all three ansatz depths. The corresponding
normalized trajectory errors, however, are
considerably larger. This suggests that the large
trajectory errors in this regime cannot be understood
from the magnitude of the current relative residual
alone. The propagation and amplification of errors
from previous steps must also be taken into account.

\begin{figure}[htbp]
    \centering
    \includegraphics[width=0.85\linewidth]
    {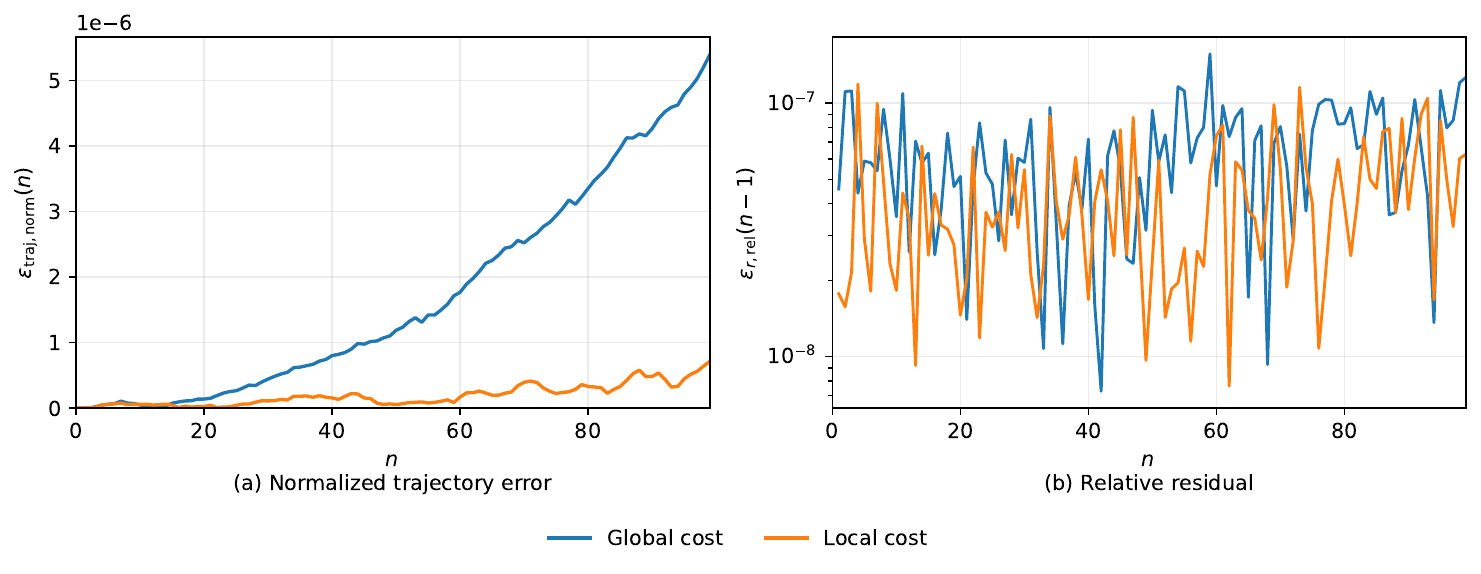}
    \caption{Evolution of (a) the normalized trajectory
    error and (b) the relative residual for the linear
    pendulum with $h=0.01$, $\omega=1$, and $r=2$,
    using the global and local cost functions.
    The residual is plotted at the index of the
    trajectory point produced by the corresponding
    VQLS solve.}
    \label{fig:linpenderrtime}
\end{figure}

To examine how errors develop during successive VQLS
solves, Fig. \ref{fig:linpenderrtime} shows the normalized
trajectory error and relative residual for
$h=0.01$, $\omega=1$, and $r=2$.
For both cost functions, the residual fluctuates
within a characteristic range, while the overall
trajectory error increases over successive updates.

\begin{figure}[htbp]
    \centering
    \includegraphics[width=0.85\linewidth]
    {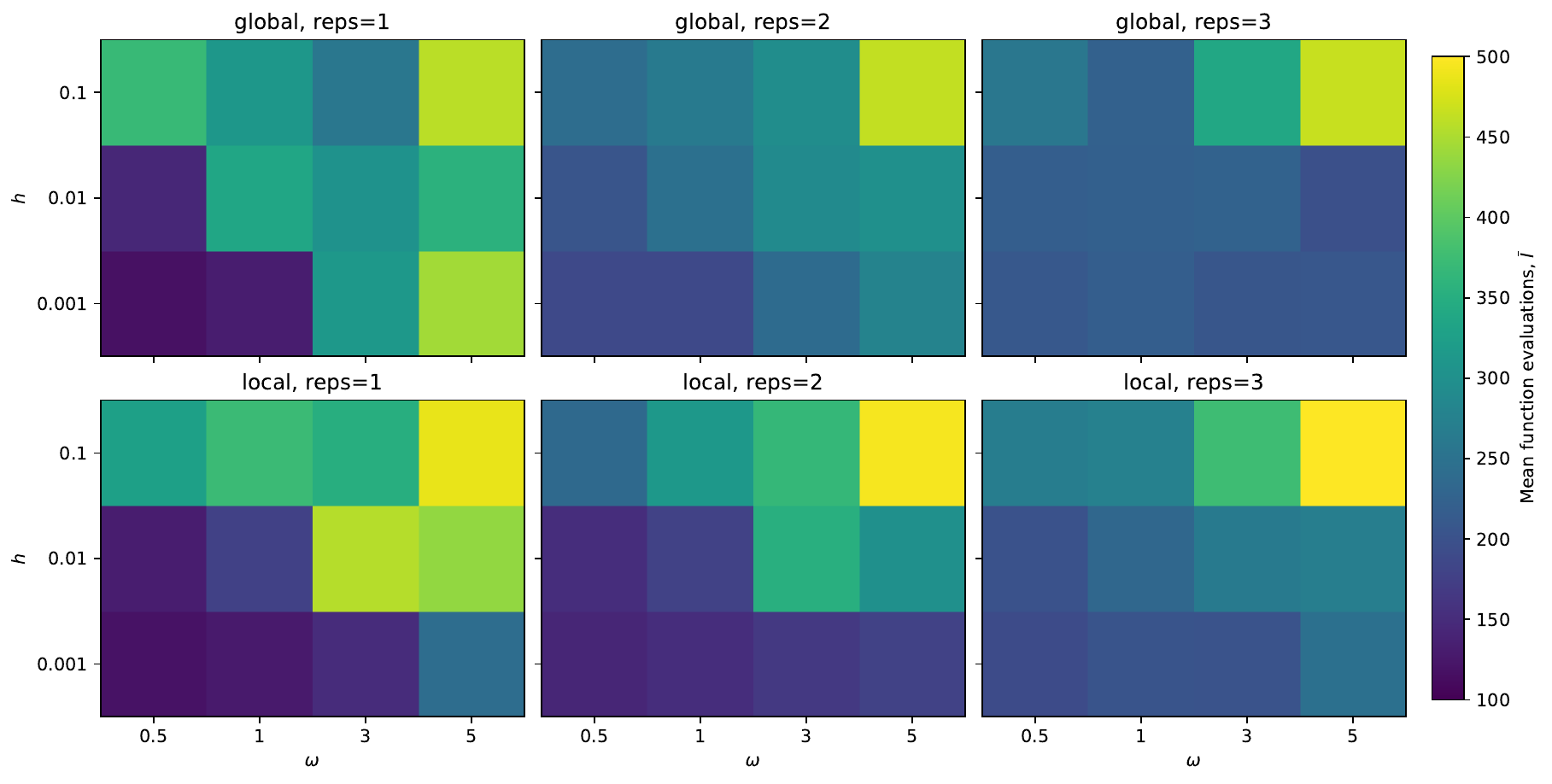}
    \caption{Mean number of optimizer function
    evaluations per time step for the linear pendulum
    over the full parameter scan. The maximum allowed
    number of function evaluations per VQLS solve is
    $500$. All panels use a common color scale.}
    \label{fig:linpenditer}
\end{figure}

Interestingly, although the residuals obtained using
the two cost functions are of comparable magnitude,
the maximum trajectory error for the global cost is
approximately an order of magnitude larger than that
for the local cost. This difference suggests that
trajectory accuracy depends not only on the magnitude
of the local solve errors but also on how these errors
are propagated through successive updates. We examine
this relation analytically in Sec. \ref{sec:onestep_error}.

Figure \ref{fig:linpenditer} shows the mean number
of optimizer function evaluations per time step.
The optimization effort generally increases in
the more difficult parameter regimes, particularly
for larger values of $h$ and $\omega$. However,
its dependence on the ansatz depth is not monotonic.

For example, at $h=0.001$ and $\omega=5$, increasing
the number of repetitions from one to three reduces
the mean number of function evaluations from
approximately $445$ to $208$ for the global cost,
while also improving the trajectory accuracy.
Thus, an increase in the number of variational
parameters does not necessarily increase the
number of optimizer evaluations.

The local cost does not show a systematic advantage
over the global cost in terms of optimization effort.
Across the parameter scan, it requires fewer mean
function evaluations in half of the cases.

For $h=0.1$ and $\omega=5$, the mean number of
evaluations approaches the maximum allowed budget
of $500$ for both cost functions. In particular,
approximately $92\%$ of the local-cost solves reach
this budget, compared with $72\%$ for the global
cost. This indicates that optimization difficulty,
in addition to the propagation and amplification
of previous-step errors, contributes to the poor
performance in this parameter regime.

\begin{figure}[htbp]
    \centering
    \includegraphics[width=0.65\linewidth]
    {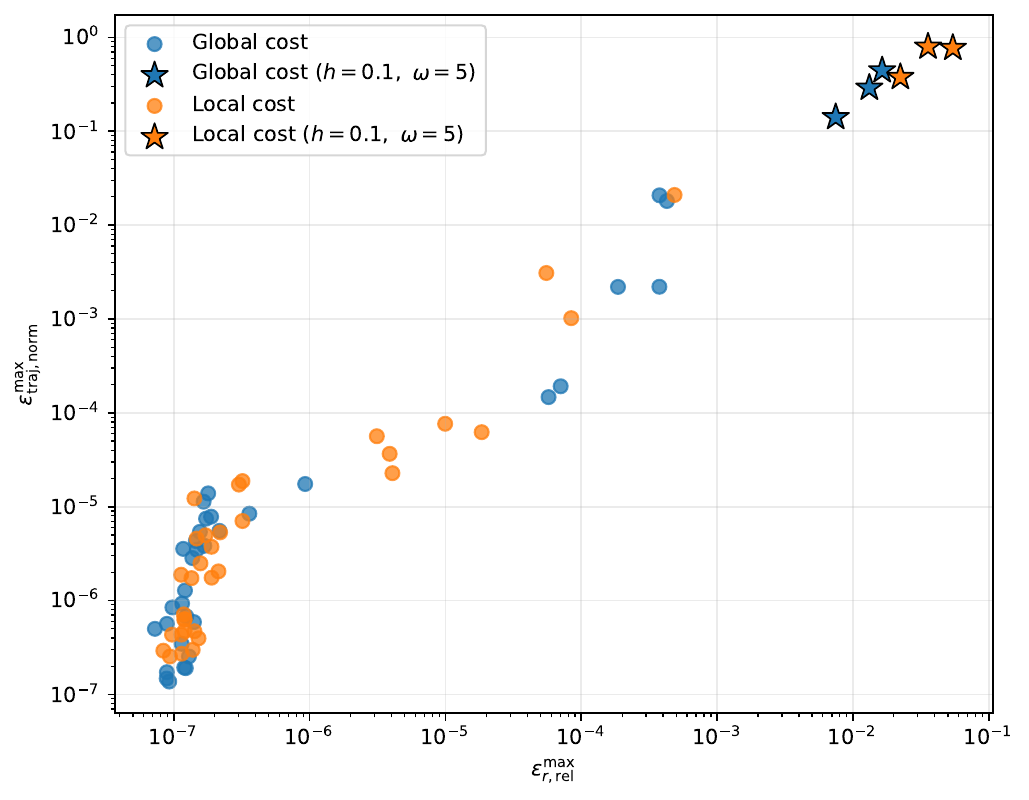}
    \caption{Normalized maximum trajectory error versus
    maximum relative residual for the linear pendulum.
    Each point represents a complete time-stepping
    simulation. Star markers indicate the parameter
    combination $h=0.1$, $\omega=5$.
    The two maxima need not occur at the same
    time step.}
    \label{fig:linpenderrscatter}
\end{figure}

Figure \ref{fig:linpenderrscatter} compares the
maximum relative residual with the normalized
maximum trajectory error across the full parameter
scan. The two quantities generally exhibit a
positive correlation, with the Pearson correlation
coefficients between their logarithms being
approximately $0.96$ and $0.97$ for the global
and local costs, respectively.

However, the relation between the two quantities
is not unique. For example, for $h=0.01$ and $r=3$,
using the local cost, the cases $\omega=0.5$ and
$\omega=5$ have comparable maximum relative
residuals of approximately $1.4\times10^{-7}$.
Nevertheless, the normalized maximum trajectory
error differs by a factor of approximately $41$.

This suggests that the largest residual encountered
during the simulation is not sufficient to determine
the accumulated trajectory error, even in the
linear benchmark. The trajectory error also depends
on the residuals introduced at the remaining time
steps and how these errors are subsequently
propagated through the Euler update.

The cases corresponding to $h=0.1$ and $\omega=5$
form a distinct region in the scatter plot. We
examine the behavior of these cases separately
below.

\paragraph{Error amplification at $h=0.1$, $\omega=5$.}

The parameter combination $h=0.1$ and $\omega=5$
requires a more detailed investigation, since the
absolute trajectory errors reach $O(10^4)$ for this
case. To understand these large errors, it is useful
to first examine the behavior of the classical
forward Euler update.

Introducing the scaled phase-space vector
\begin{equation}
    \mathbf{s}_n =
    \begin{pmatrix}
        x_n \\ y_n/\omega
    \end{pmatrix},
\end{equation}
the Euler update can be written as
\begin{equation}
    \mathbf{s}_{n+1}=M\mathbf{s}_n,
    \qquad
    M=
    \begin{pmatrix}
        1 & h\omega\\
        -h\omega & 1
    \end{pmatrix}.
\end{equation}
Using
\begin{equation}
    M^{T}M=(1+h^2\omega^2)I,
\end{equation}
we obtain
\begin{equation*}
    \|\mathbf{s}_{n+1}\|_2^2
    = \mathbf{s}_n^T M^T M \mathbf{s}_n
    = (1+h^2\omega^2)\|\mathbf{s}_n\|_2^2.
\end{equation*}
Repeated application of this relation gives
the magnitude of the phase-space vector evolves as
\begin{equation}
    \|\mathbf{s}_n\|_2
    =
    g_n\|\mathbf{s}_0\|_2,
    \qquad
    g_n=(1+h^2\omega^2)^{n/2}.
    \label{eq:euler_amplification}
\end{equation}

Thus, unlike the continuous linear pendulum, the
forward Euler solution exhibits artificial amplitude
growth. For $h=0.1$ and $\omega=5$, the amplification
factor after $99$ updates is approximately
$6.27\times10^4$. Although this growth is common to
both the classical and VQLS time-stepping procedures,
any deviation introduced by a VQLS solve can also
be amplified through subsequent Euler updates.

\begin{figure}[htbp]
    \centering
    \includegraphics[width=\linewidth]
    {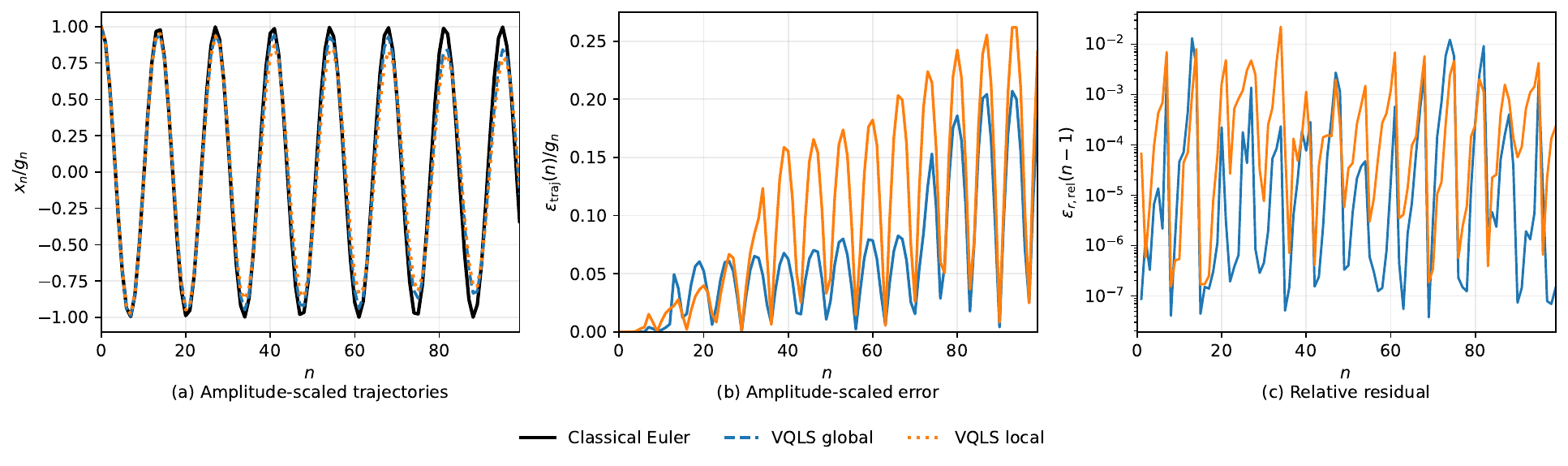}
    \caption{Detailed investigation of the linear
    pendulum for $h=0.1$, $\omega=5$, and $r=2$.
    Panels show (a) amplitude-scaled displacement
    trajectories, (b) displacement errors scaled by
    the Euler amplification factor $g_n$, and
    (c) relative residuals for the global and local
    cost functions.}
    \label{fig:linpendoutlier}
\end{figure}

To distinguish this amplification from the errors
introduced by VQLS, Fig. \ref{fig:linpendoutlier}
shows the displacement trajectories and trajectory
errors after scaling by the analytical factor $g_n$.
While both VQLS trajectories retain the oscillatory
behavior of the classical Euler solution, noticeable
deviations remain after removing the amplitude growth.
The maximum amplitude-scaled displacement errors
are approximately $0.21$ and $0.26$ for the global
and local costs, respectively.

The corresponding relative residuals fluctuate
throughout the evolution, with maximum values of
approximately $0.013$ and $0.022$. These observations
indicate that the large absolute trajectory errors
arise not only from the local solve errors but also
from their propagation through the amplifying Euler
dynamics.

The amplification of previous-step errors can be
examined more directly by considering the
phase-space error
\begin{equation}
    \mathbf{e}_n=
    \tilde{\mathbf{s}}_n-\mathbf{s}_n,
\end{equation}
where $\tilde{\mathbf{s}}_n$ denotes the reconstructed
VQLS phase-space vector. Defining the current
step error as
\begin{equation}
    \boldsymbol{\eta}_n
    =
    \tilde{\mathbf{s}}_{n+1}
    -M\tilde{\mathbf{s}}_n,
\end{equation}
the error evolves according to
\begin{equation}
    \mathbf{e}_{n+1}
    =
    M\mathbf{e}_n+\boldsymbol{\eta}_n.
    \label{eq:linear_error_recurrence}
\end{equation}
The first term describes the error inherited from
the previous step, while the second term is the
new error introduced by the current VQLS solve
and reconstruction.

From the structure of $M$, we obtain
\begin{equation}
    \|M\mathbf{e}_n\|_2
    =
    \sqrt{1+h^2\omega^2}\,
    \|\mathbf{e}_n\|_2.
\end{equation}
Therefore, the same amplification mechanism
observed in the classical Euler solution also
acts on the inherited phase-space error.
\begin{figure}[htbp]
    \centering
    \includegraphics[width=\linewidth]
    {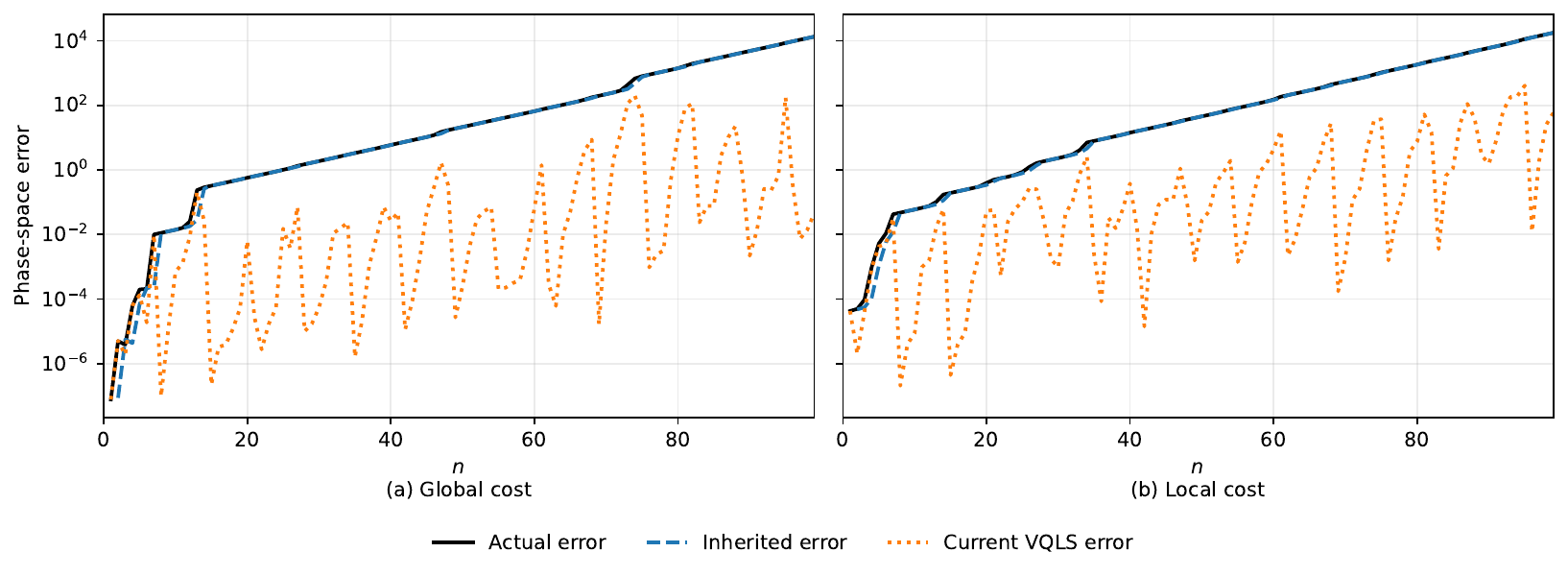}
    \caption{Phase-space error decomposition for
    the linear pendulum at $h=0.1$, $\omega=5$,
    and $r=2$, using (a) the global cost and
    (b) the local cost. The actual phase-space
    error is compared with the inherited
    contribution $\|M\mathbf{e}_n\|_2$ and the
    current-step contribution
    $\|\boldsymbol{\eta}_n\|_2$.}
    \label{fig:linpendoutlier_decomp}
\end{figure}

Figure \ref{fig:linpendoutlier_decomp} compares the
magnitudes of the actual phase-space error and
the two contributions in Eq.
\eqref{eq:linear_error_recurrence}. The inherited
contribution dominates in $93$ and $95$ of the
$99$ updates for the global and local costs,
respectively. Moreover, the actual phase-space
error closely follows the inherited contribution
during most of the evolution.

These results show that the exceptionally large
absolute trajectory errors observed for
$h=0.1$ and $\omega=5$ should not be attributed
solely to poor local VQLS solves. The amplification
of previously introduced errors through the
forward Euler update plays a major role in
determining the final trajectory accuracy.

The linear pendulum results demonstrate that
trajectory accuracy depends on both the accuracy
of the individual VQLS solves and the properties
of the discrete dynamical update. In particular,
the forward Euler amplification mechanism can
produce substantial accumulated errors even
when the relative residuals remain comparatively
small. This provides a baseline for investigating
how error propagation changes when the previous-step
dependence becomes nonlinear.

%----------------------------------------------------
\subsection{Nonlinear pendulum: Nonlinear previous-step dependence}
\label{sec:nonlinear_results}

We next consider the nonlinear pendulum, for which
the reconstructed displacement from the previous
time step enters the construction of the next
right-hand side through $\sin x_n$. Unlike the
linear benchmark, the propagation of previous-step
errors therefore depends on the evolving state.
We examine how this affects the accuracy and
optimization effort of repeated VQLS solves.

\begin{figure}[htbp]
    \centering
    \includegraphics[width=\linewidth]
    {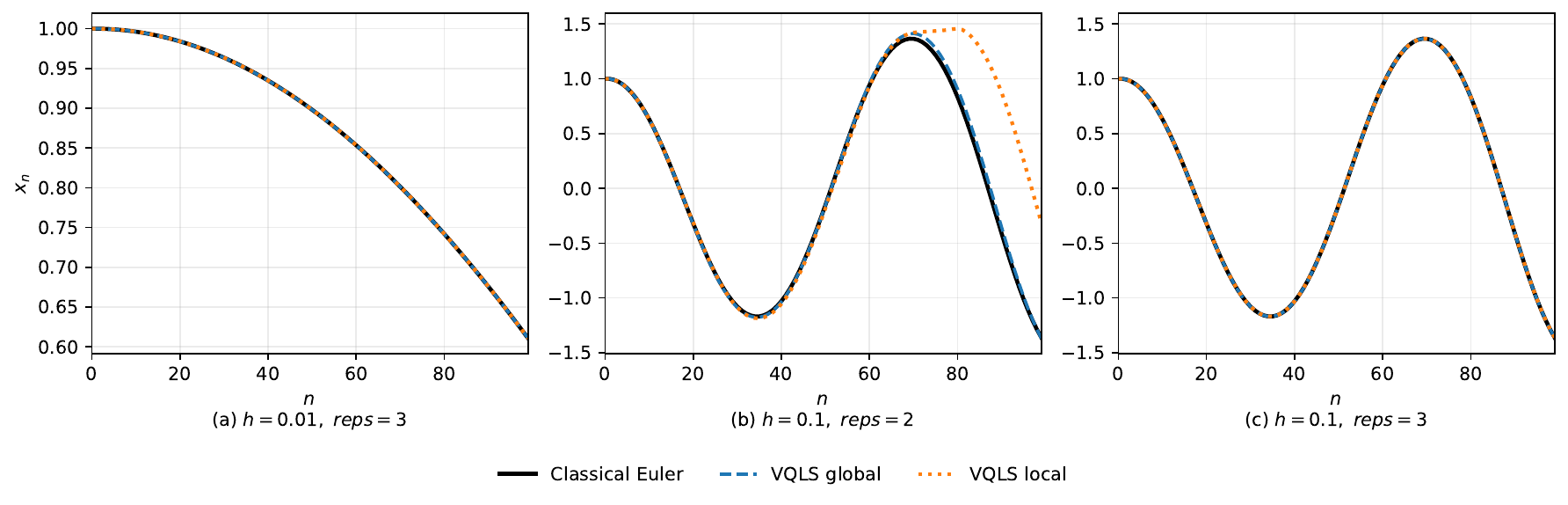}
    \caption{Representative trajectories for the
    nonlinear pendulum at $\omega=1$, comparing
    the classical Euler solution with the VQLS
    solutions obtained using the global and local
    cost functions. Panels correspond to
    (a) $h=0.01$, $r=3$,
    (b) $h=0.1$, $r=2$, and
    (c) $h=0.1$, $r=3$.
    All simulations contain $99$ successive
    Euler updates.}
    \label{fig:nonlinpendtraj}
\end{figure}

Figure \ref{fig:nonlinpendtraj} shows representative
trajectories for the nonlinear pendulum. For
$h=0.01$, $\omega=1$, and $r=3$, the trajectories
obtained using both cost functions agree closely
with the classical Euler solution.

The dependence on the cost function becomes more
apparent for $h=0.1$ and $r=2$, where the local-cost
trajectory shows considerably larger deviations
from the classical reference than the global-cost
trajectory. Increasing the number of repetitions
to three substantially improves the agreement
for both cost functions. In this case, the maximum
trajectory error decreases from approximately
$7.6\times10^{-2}$ to $5.5\times10^{-5}$ for the
global cost, and from $1.3$ to
$2.1\times10^{-3}$ for the local cost.

These examples illustrate the sensitivity of the
nonlinear time-stepping procedure to the choice
of cost function and ansatz depth. Their dependence
across the full parameter scan is examined below.

\begin{figure}[htbp]
    \centering
    \includegraphics[width=\linewidth]
    {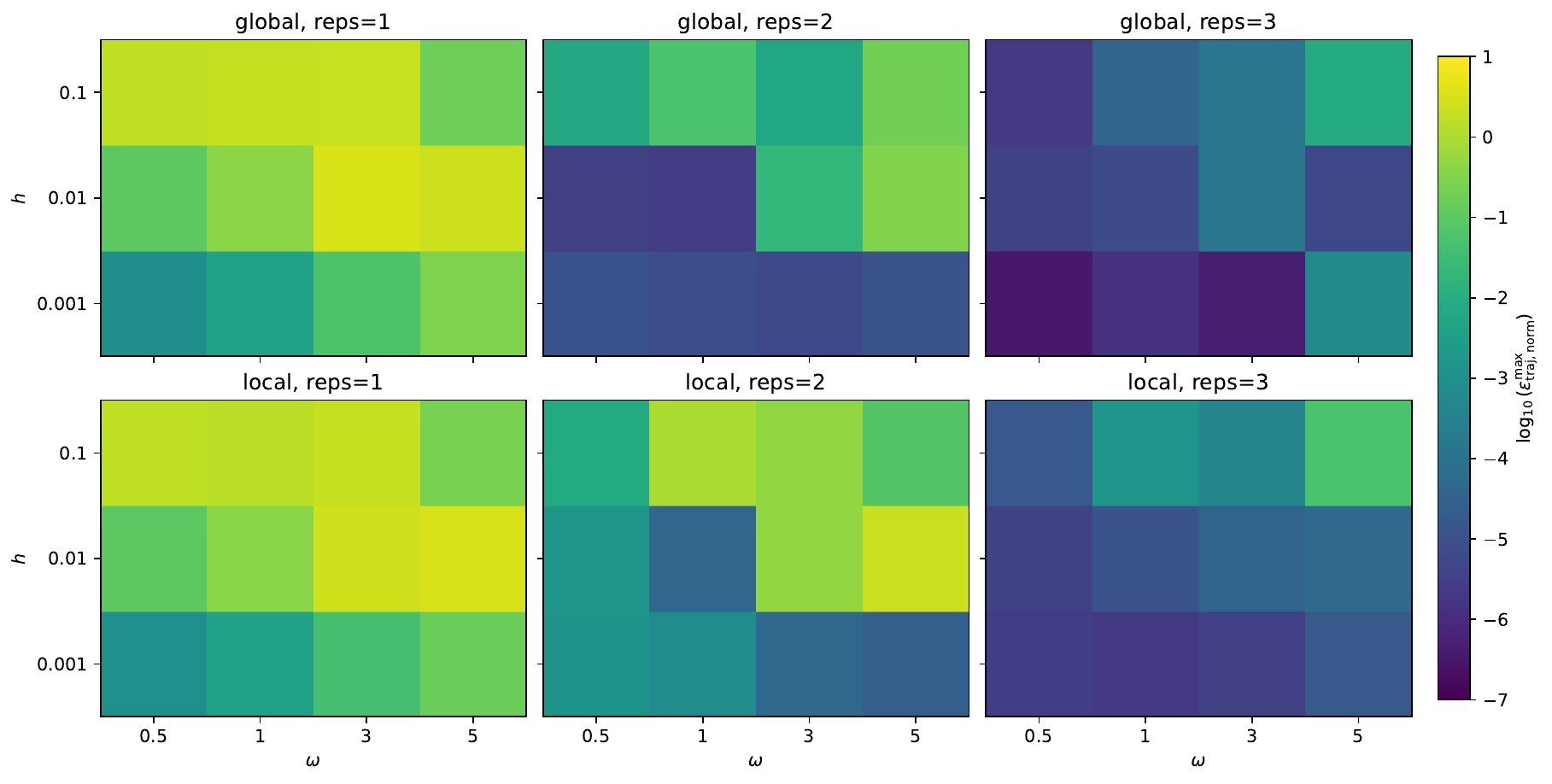}
    \caption{Normalized maximum trajectory error
    for the nonlinear pendulum over the full
    parameter scan. Rows correspond to the global
    and local cost functions, and columns correspond
    to the number of ansatz repetitions. The
    logarithmic color scale is the same as in
    Fig. \ref{fig:linpendtrajerr}.}
    \label{fig:nonlinpendtrajerr}
\end{figure}

Figure \ref{fig:nonlinpendtrajerr} shows the
normalized maximum trajectory error over the
full nonlinear parameter scan. The errors
generally increase with $h$, although their
dependence on $h$ and $\omega$ is not monotonic
throughout the parameter grid.

The effect of ansatz depth is particularly
pronounced in this benchmark. Increasing the
number of repetitions from one to three reduces
the median normalized trajectory error from
$3.4\times10^{-1}$ to $6.2\times10^{-6}$ for
the global cost, and from $3.2\times10^{-1}$
to $1.7\times10^{-5}$ for the local cost.
For both cost functions, three repetitions
give smaller trajectory errors than one
repetition at every parameter combination
considered here.

However, increasing the ansatz depth does not
always improve the trajectory accuracy. For
example, at $h=0.001$ and $\omega=5$, the
normalized trajectory error for the global
cost increases from approximately
$1.1\times10^{-5}$ to $6.4\times10^{-4}$
when the number of repetitions is increased
from two to three. Thus, the observed
performance depends on both the variational
representation and the optimization procedure.

The global cost gives smaller trajectory errors
than the local cost in $25$ of the $36$ matched
parameter cases. Nevertheless, neither cost
function is uniformly superior across the
parameter scan.

\begin{figure}[htbp]
    \centering
    \includegraphics[width=\linewidth]
    {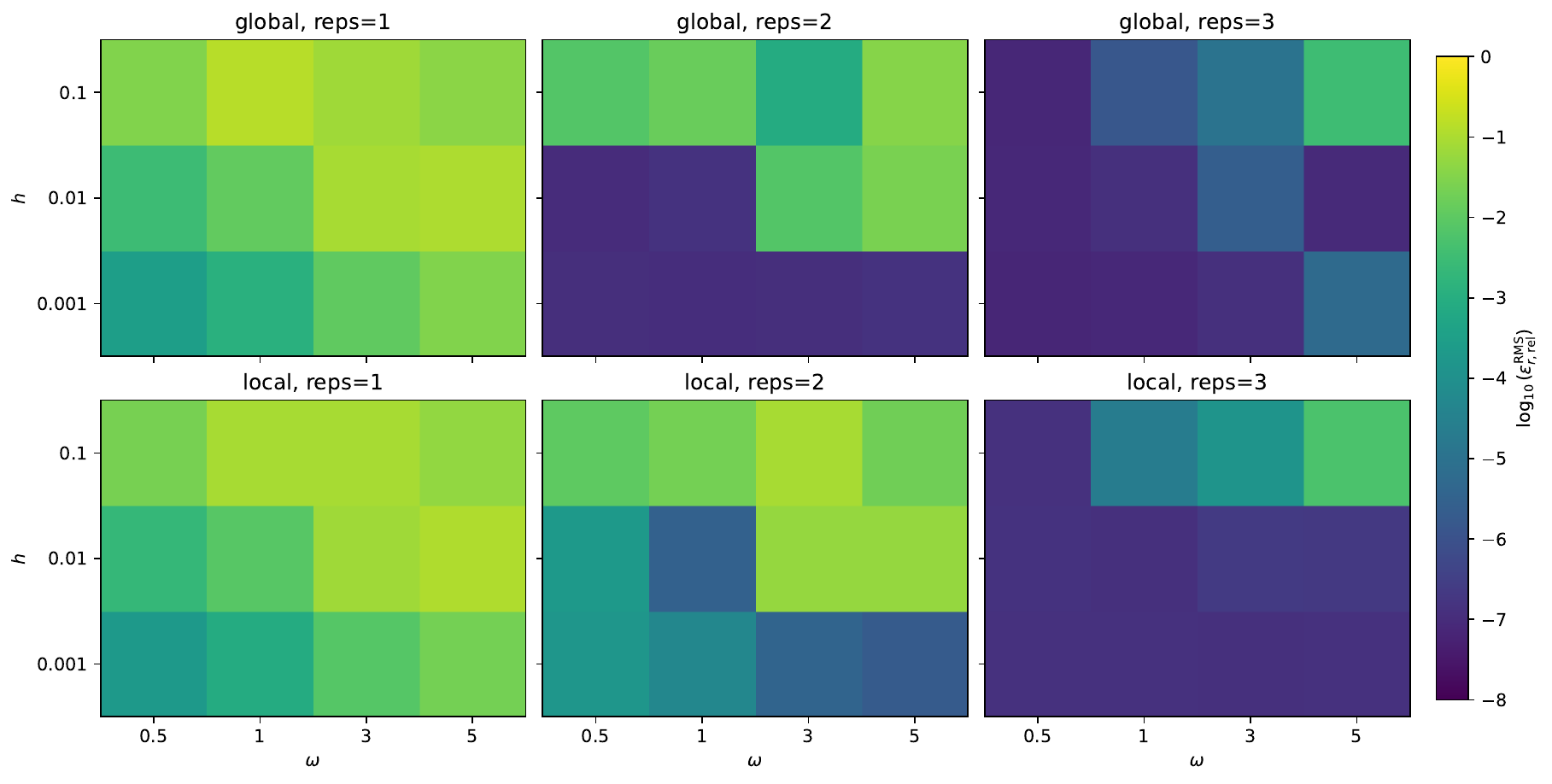}
    \caption{RMS relative residual for the
    nonlinear pendulum over the full parameter
    scan. Rows correspond to the global and
    local cost functions, and columns correspond
    to the number of ansatz repetitions.
    The logarithmic color scale is the same as
    in Fig. \ref{fig:linpendrmsreserr}.}
    \label{fig:nonlinpendreserr}
\end{figure}

Figure \ref{fig:nonlinpendreserr} shows the RMS
relative residual over the nonlinear parameter
scan. Similar to the trajectory errors, the
residuals decrease considerably with increasing
ansatz depth. For both cost functions, increasing
the number of repetitions from one to three
reduces the median RMS relative residual by
more than five orders of magnitude. This
indicates that the improvement in trajectory
accuracy observed in Fig. \ref{fig:nonlinpendtrajerr}
is largely associated with improved local
linear-system accuracy.

However, the improvement in residual error
does not always translate into an improvement
in trajectory accuracy. For example, at
$h=0.01$ and $\omega=1$, increasing the number
of repetitions from two to three for the global
cost reduces the RMS relative residual from
$1.46\times10^{-7}$ to $1.27\times10^{-7}$,
while the normalized maximum trajectory error
increases from $2.89\times10^{-6}$ to
$7.15\times10^{-6}$.

Thus, even when the individual linear systems
are solved to comparable relative accuracy,
the trajectory errors may differ depending
on how the local errors are propagated through
successive updates.

\begin{figure}[htbp]
    \centering
    \includegraphics[width=0.85\linewidth]
    {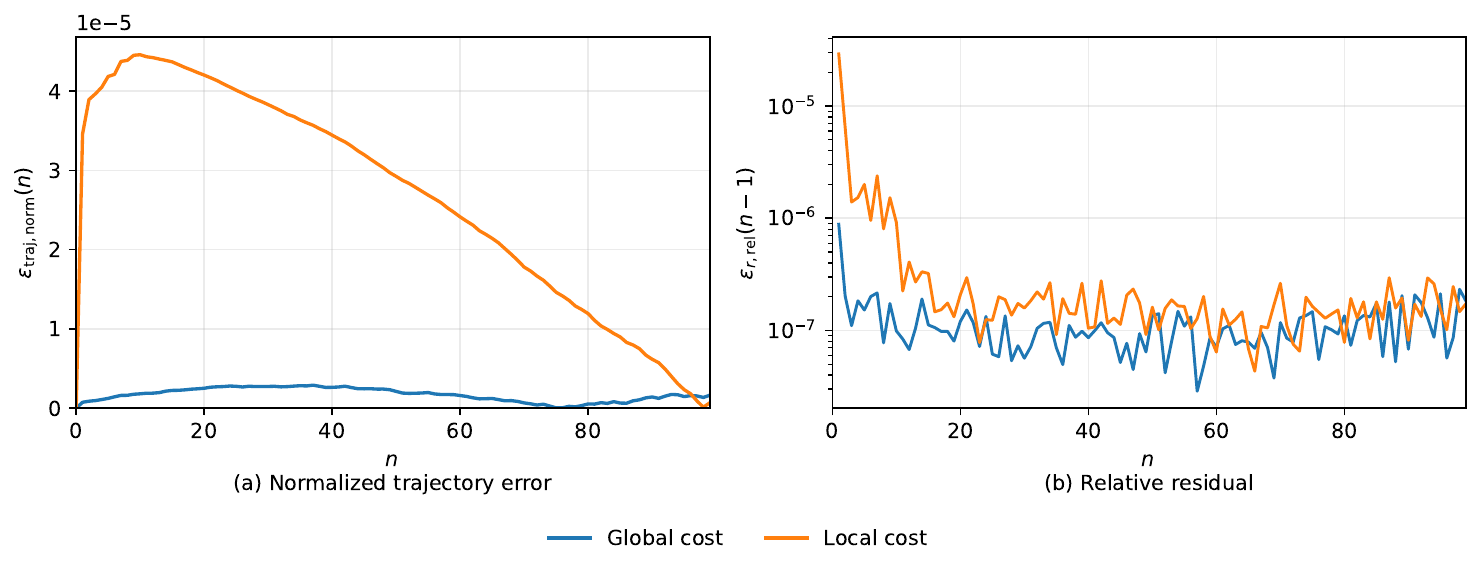}
    \caption{Evolution of (a) the normalized
    trajectory error and (b) the relative residual
    for the nonlinear pendulum with $h=0.01$,
    $\omega=1$, and $r=2$, using the global and
    local cost functions. The residual is plotted
    at the index of the trajectory point produced
    by the corresponding VQLS solve.}
    \label{fig:nonlinpenderrtime}
\end{figure}

Figure \ref{fig:nonlinpenderrtime} shows the
evolution of the normalized trajectory error
and relative residual for $h=0.01$, $\omega=1$,
and $r=2$, corresponding to the same parameter
combination considered in the linear benchmark.

For this particular case, the trajectory error
obtained using the local cost reaches its
maximum during the initial updates and
subsequently decreases. Although its maximum
trajectory error is approximately $15$ times
larger than that for the global cost, its
final trajectory error is smaller.

Across the full nonlinear parameter scan,
the maximum trajectory error occurs before
the final update in $31$ of the $72$ simulations.
Thus, the final trajectory error does not
necessarily characterize the accuracy over
the entire evolution. This motivates the
use of the maximum trajectory error as the
main trajectory-level diagnostic in the
present study.

\begin{figure}[htbp]
    \centering
    \includegraphics[width=\linewidth]
    {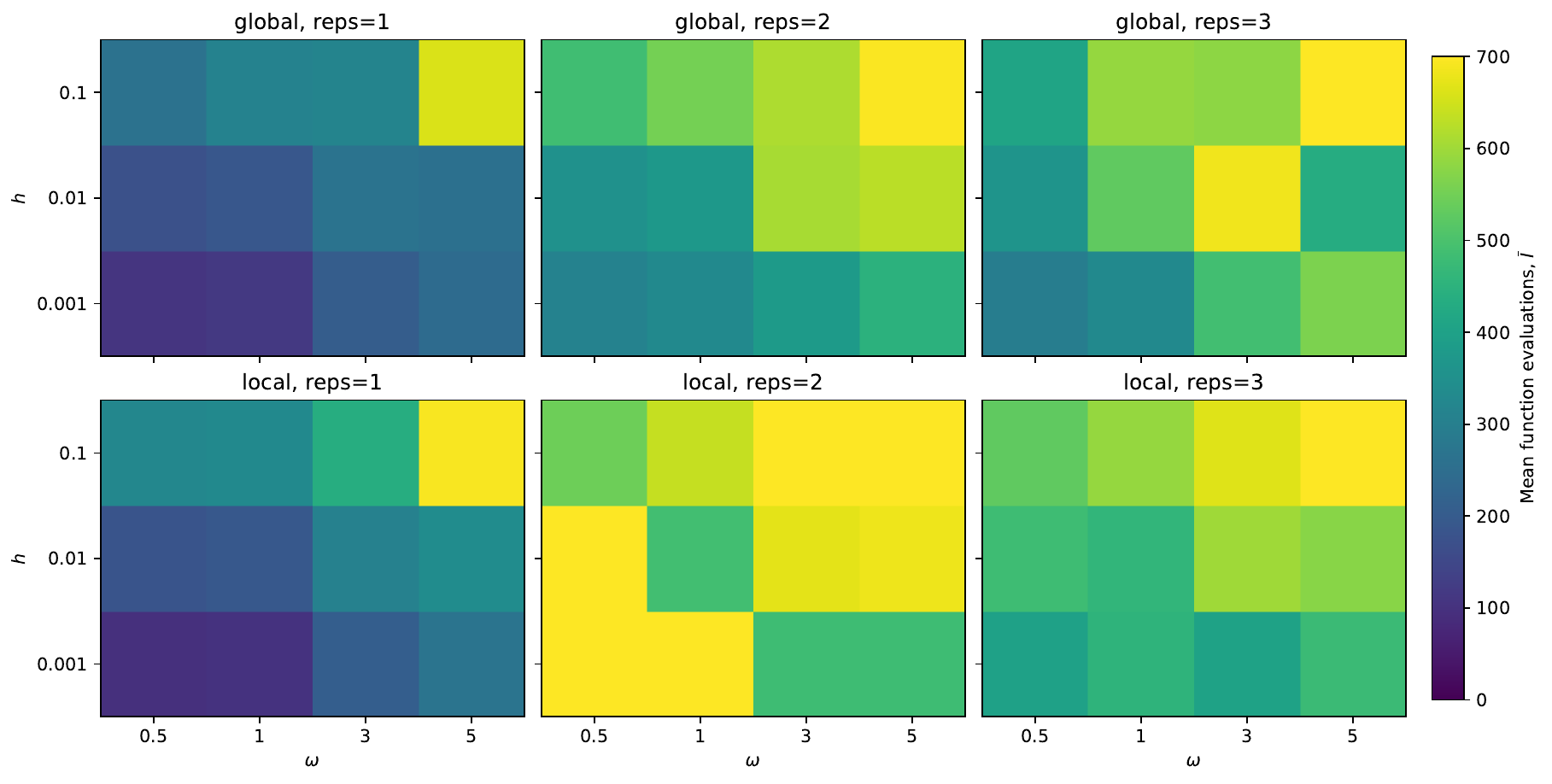}
    \caption{Mean number of optimizer function
    evaluations per Euler update for the
    nonlinear pendulum over the full parameter
    scan. The maximum allowed number of
    function evaluations per VQLS solve is
    $700$.}
    \label{fig:nonlinpenditer}
\end{figure}

Figure \ref{fig:nonlinpenditer} shows the mean
number of optimizer function evaluations per
Euler update for the nonlinear pendulum.
Unlike the linear benchmark, increasing the
ansatz depth from one to two repetitions
generally requires considerably more optimizer
evaluations. However, a further increase in
depth does not necessarily increase the
optimization effort.

This behavior is particularly apparent for the
local cost. Approximately $64\%$ of the VQLS
solves with two repetitions reach the maximum
evaluation budget of $700$, compared with
$19\%$ for three repetitions. For example,
at $h=0.001$ and $\omega=1$, all $99$ solves
with two repetitions exhaust the evaluation
budget, while only one solve does so with
three repetitions. At the same time, the
normalized trajectory error decreases from
$7.2\times10^{-4}$ to $2.2\times10^{-6}$.

Over the full parameter scan, approximately
$18\%$ of the global-cost solves and $30\%$
of the local-cost solves exhaust the available
evaluation budget. The local cost also requires
more mean function evaluations in $29$ of the
$36$ matched parameter cases.

These results indicate that the observed
trajectory accuracy depends on both the
ansatz and the optimization procedure. In
particular, some of the errors observed in
the more difficult parameter regimes may be
associated with insufficient optimization
within the allocated evaluation budget.

\begin{figure}[htbp]
    \centering
    \includegraphics[width=0.65\linewidth]
    {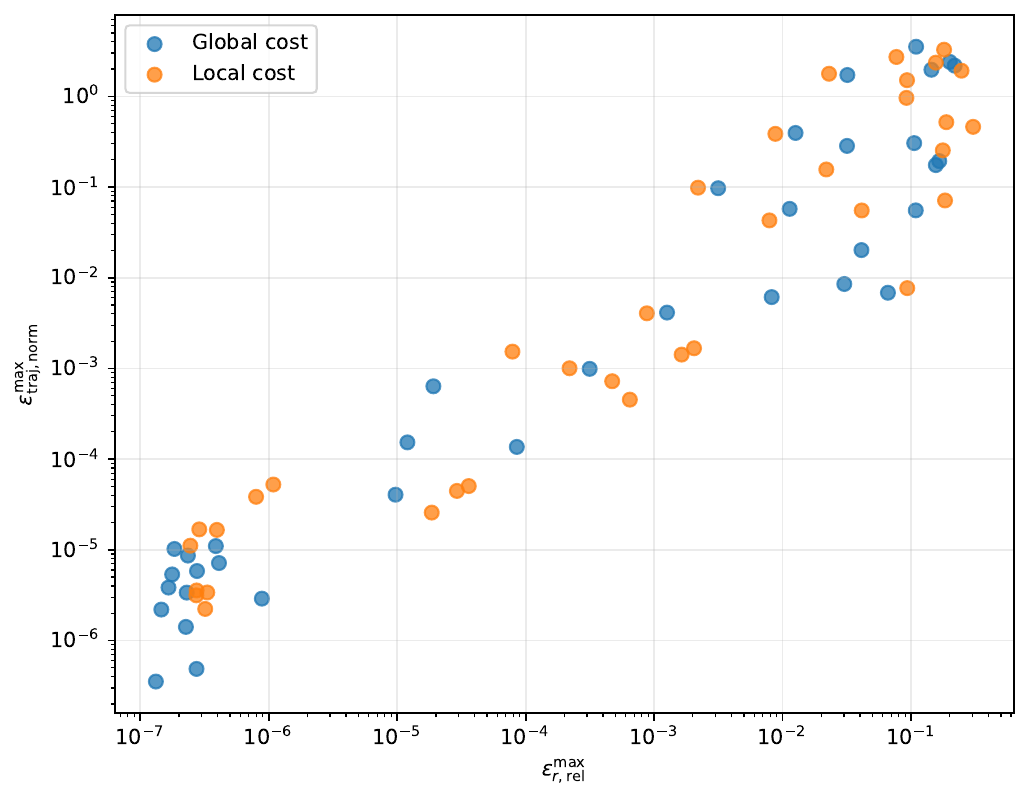}
    \caption{Normalized maximum trajectory error
    versus maximum relative residual for the
    nonlinear pendulum over the full parameter
    scan. Each point represents a complete
    simulation consisting of $99$ VQLS solves.
    The two maxima need not occur at the
    same Euler step.}
    \label{fig:nonlinpendresscatter}
\end{figure}

Figure \ref{fig:nonlinpendresscatter} compares the
maximum relative residual with the normalized
maximum trajectory error over the nonlinear
parameter scan. The two quantities exhibit a
strong positive correlation, with the Pearson
correlation coefficients between their logarithms
being approximately $0.96$ and $0.94$ for the
global and local costs, respectively.

However, larger residuals do not always lead to
larger trajectory errors. For example, at
$h=0.1$ and $r=3$, increasing $\omega$ from
$1$ to $3$ for the local cost increases the
maximum relative residual by a factor of
approximately eight, while the normalized
maximum trajectory error decreases by a factor
of approximately three.

Similar variations were also observed in the
linear benchmark. Therefore, the spread in the
residual--trajectory relation cannot be
attributed solely to nonlinear previous-step
dependence. A more detailed understanding
requires consideration of how the errors
introduced at individual steps are propagated
through the dynamical update.

The nonlinear pendulum results show a strong
dependence on the ansatz depth and optimization
behavior. Increasing the ansatz depth
substantially improves the accuracy in many
parameter regimes, although the improvement
is not uniform. Together with the local solve
errors, the nonlinear dependence of the
right-hand side on the reconstructed solution
must be considered when analyzing the
propagation of trajectory errors.

%-------------------------------------------------------------
\subsection{Comparison of linear and nonlinear pendulum results}
\label{sec:comparison_results}

The results of the two benchmarks show several common
features. In both cases, the trajectory accuracy depends
on the local solve accuracy, ansatz depth, cost function,
and numerical parameters. However, the nonlinear benchmark
exhibits a stronger dependence on ansatz depth and
optimization behavior. The median normalized maximum
trajectory errors are of $O(10^{-6})$ for the linear
pendulum and $O(10^{-3})$ for the nonlinear pendulum
when considering the full parameter scans for both
cost functions separately.

The difference between the two benchmarks is also visible
in the optimization effort. While neither cost function
shows a systematic advantage in the linear benchmark,
the global cost requires fewer function evaluations
in most of the nonlinear parameter cases. Furthermore,
a larger fraction of the nonlinear VQLS solves
exhausts the available optimizer budget.

Despite these differences, the residual--trajectory
scatter plots show a strong positive correlation in
both benchmarks. In particular, the correlation
coefficients for the global cost are nearly identical.
Thus, variations in trajectory accuracy at comparable
residual levels are not exclusive to nonlinear
time stepping, as demonstrated by the linear
pendulum results.

It should be noted that the two benchmarks differ
not only in their previous-step dependence but also
in their matrix dimensions, variational representations,
and optimizer settings. Therefore, the differences
in numerical performance cannot be attributed solely
to the nonlinear term. To examine the role of nonlinear
previous-step dependence more directly, we consider
the propagation of errors analytically in the
following section.

%----------------------------------------------------------
\section{Discussion and limitations}
\label{sec:discussion}

\subsection{One-step error propagation}
\label{sec:onestep_error}

The numerical observations in Sec. \ref{sec:results}
can be understood more directly by examining how
errors enter and propagate through successive
VQLS solves. We first consider a perturbation analysis of the linear system solved at each time step, following the standard framework of numerical linear algebra \cite{Higham}. At time step $n$, let the classical
Euler update be written as
\begin{equation}
    A_n\mathbf{u}_{n+1}=\mathbf{b}_n,
\end{equation}
where $\mathbf{u}_{n+1}$ denotes the augmented
solution vector from which the next state is
extracted.

In the VQLS time-stepping procedure, the right-hand
side is constructed from the reconstructed
previous-step solution. Thus, we write
\begin{equation}
    \tilde{\mathbf{b}}_n
    =
    \mathbf{b}_n+\delta\mathbf{b}_n,
\end{equation}
where $\delta\mathbf{b}_n$ represents the perturbation
inherited from the previous steps.

The reconstructed solution obtained from the current
VQLS solve satisfies
\begin{equation}
    A_n\tilde{\mathbf{u}}_{n+1}
    =
    \tilde{\mathbf{b}}_n+\mathbf{r}_n,
\end{equation}
where
\begin{equation}
    \mathbf{r}_n
    =
    A_n\tilde{\mathbf{u}}_{n+1}
    -\tilde{\mathbf{b}}_n
\end{equation}
is the residual vector of the current solve.
Subtracting the classical system gives
\begin{equation}
    A_n
    (\tilde{\mathbf{u}}_{n+1}-\mathbf{u}_{n+1})
    =
    \delta\mathbf{b}_n+\mathbf{r}_n.
\end{equation}
For an invertible matrix $A_n$, we obtain
\begin{equation}
    \tilde{\mathbf{u}}_{n+1}-\mathbf{u}_{n+1}
    =
    A_n^{-1}\delta\mathbf{b}_n
    +
    A_n^{-1}\mathbf{r}_n.
    \label{eq:onestep_identity}
\end{equation}
Taking the Euclidean norm gives
\begin{equation}
    \|\tilde{\mathbf{u}}_{n+1}-\mathbf{u}_{n+1}\|_2
    \leq
    \|A_n^{-1}\|_2
    \left(
        \|\delta\mathbf{b}_n\|_2
        +
        \|\mathbf{r}_n\|_2
    \right).
    \label{eq:onestep_bound}
\end{equation}

Equation \eqref{eq:onestep_identity} separates the
error into two contributions. The first arises
from the perturbation already present in the
right-hand side before the current optimization
begins. The second is the error introduced by
the current VQLS solve and reconstruction.
Even an exact solution of the perturbed linear
system would therefore retain the inherited
contribution.

For the linear pendulum, the propagation of
the inherited phase-space error was examined
in Sec. \ref{sec:linear_results}. Here, we
investigate the corresponding contributions
for the nonlinear pendulum.

\begin{figure}[htbp]
    \centering
    \includegraphics[width=\linewidth]
    {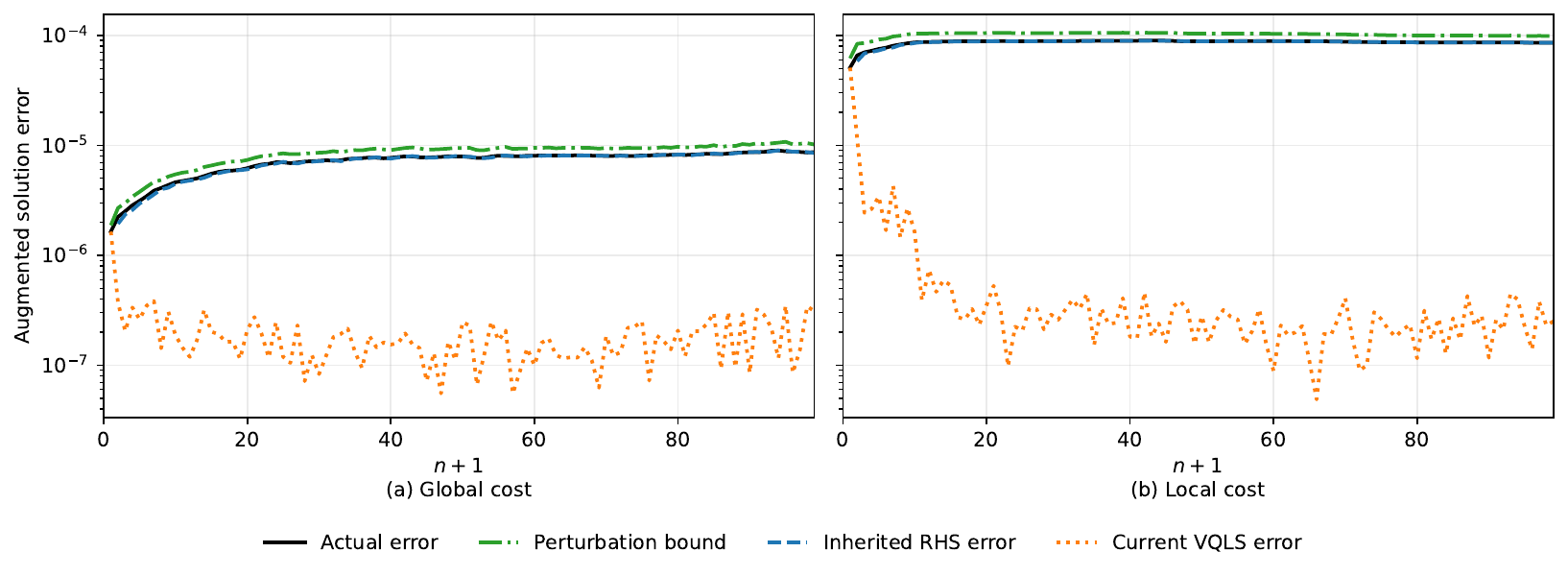}
    \caption{One-step error decomposition for the
    nonlinear pendulum with $h=0.01$, $\omega=1$,
    and $r=2$, using (a) the global cost and
    (b) the local cost. The actual augmented
    solution error is compared with the
    perturbation bound, the inherited
    right-hand-side contribution, and the
    current VQLS residual contribution.}
    \label{fig:onestep_error}
\end{figure}

To examine Eq. \eqref{eq:onestep_identity}
numerically, we consider the nonlinear pendulum
with $h=0.01$, $\omega=1$, and $r=2$, corresponding
to the parameter combination considered in
Fig. \ref{fig:nonlinpenderrtime}.

For each update, we calculate the actual error
in the augmented solution vector,
\begin{equation}
    E_{n+1}^{\mathrm{actual}}
    =
    \|\tilde{\mathbf{u}}_{n+1}
    -\mathbf{u}_{n+1}\|_2,
\end{equation}
and its upper bound,
\begin{equation}
    E_{n+1}^{\mathrm{bound}}
    =
    \|A_n^{-1}\|_2
    \left(
        \|\delta\mathbf{b}_n\|_2
        +
        \|\mathbf{r}_n\|_2
    \right).
    \label{eq:numerical_bound}
\end{equation}
The inherited and current-step contributions
are evaluated separately as
\begin{equation}
    E_{n+1}^{\mathrm{RHS}}
    =
    \|A_n^{-1}\delta\mathbf{b}_n\|_2,
    \qquad
    E_{n+1}^{\mathrm{VQLS}}
    =
    \|A_n^{-1}\mathbf{r}_n\|_2.
    \label{eq:error_contributions}
\end{equation}

Figure \ref{fig:onestep_error} shows the
corresponding results for both cost functions.
The perturbation bound remains above the
actual augmented solution error throughout
the evolution. The inherited contribution
exceeds the current VQLS contribution in
$98$ of the $99$ updates for both cost
functions. Thus, after the initial updates,
a substantial part of the error is already
present in the right-hand side rather than
introduced by the current solve.

It is also interesting to compare the
local-cost result with the displacement
error in Fig. \ref{fig:nonlinpenderrtime}.
Although the displacement error decreases
considerably towards the end of the evolution,
the error in the augmented solution vector
remains comparatively large. The reduction
in displacement error should therefore not
be interpreted as a corresponding recovery
of the full solution accuracy.

\paragraph{Nonlinear previous-step dependence.}

For the nonlinear pendulum, the inherited
right-hand-side perturbation takes the form
\begin{equation}
    \delta\mathbf{b}_n=
    \begin{pmatrix}
        \delta x_n &
        \delta y_n &
        0&
        0&
        \delta z_n&
        0&
        0&
        0
    \end{pmatrix}^T,
\end{equation}
where
\begin{equation}
    \delta x_n=\tilde{x}_n-x_n,
    \qquad
    \delta y_n=\tilde{y}_n-y_n,
\end{equation}
and
\begin{equation}
    \delta z_n
    =
    \sin(x_n+\delta x_n)-\sin x_n.
    \label{eq:delta_z_exact}
\end{equation}

Expanding about the classical reference displacement,
we obtain
\begin{equation}
    \delta z_n
    =
    \cos x_n\,\delta x_n
    -
    \frac{1}{2}\sin x_n\,(\delta x_n)^2
    +
    O((\delta x_n)^3).
    \label{eq:delta_z_expansion}
\end{equation}
Thus, to leading order, the inherited nonlinear
perturbation depends on the instantaneous
displacement through the factor $\cos x_n$.

However, since the sine function satisfies
\begin{equation}
    |\sin\tilde{x}_n-\sin x_n|
    \leq
    |\tilde{x}_n-x_n|,
    \label{eq:sine_lipschitz}
\end{equation}
the nonlinear term itself does not necessarily
amplify the displacement error. Instead, it
changes the sensitivity of the subsequent
update to the previous-step error.

Denoting the errors introduced in the reconstructed
displacement and velocity by $\eta_n^x$ and
$\eta_n^y$, respectively, the error in the
nonlinear Euler update satisfies
\begin{align}
    \delta x_{n+1}
    &=
    \delta x_n+h\delta y_n+\eta_n^x,
    \\
    \delta y_{n+1}
    &=
    \delta y_n-h\omega^2\delta z_n+\eta_n^y.
    \label{eq:nonlinear_error_recurrence}
\end{align}
The quantities $\eta_n^x$ and $\eta_n^y$ correspond
to the displacement and velocity components of
$A_n^{-1}\mathbf{r}_n$.

For sufficiently small displacement errors, using
Eq. \eqref{eq:delta_z_expansion}, this recurrence
can be approximated as
\begin{equation}
    \begin{pmatrix}
        \delta x_{n+1}\\
        \delta y_{n+1}
    \end{pmatrix}
    =
    J_n
    \begin{pmatrix}
        \delta x_n\\
        \delta y_n
    \end{pmatrix}
    +
    \begin{pmatrix}
        \eta_n^x\\
        \eta_n^y
    \end{pmatrix}
    +
    \begin{pmatrix}
        0\\
        O(h\omega^2(\delta x_n)^2)
    \end{pmatrix},
    \label{eq:nonlinear_linearized_error}
\end{equation}
where
\begin{equation}
    J_n=
    \begin{pmatrix}
        1 & h\\
        -h\omega^2\cos x_n & 1
    \end{pmatrix}.
    \label{eq:nonlinear_jacobian}
\end{equation}

Unlike the linear error recurrence discussed in
Sec. \ref{sec:linear_results}, the propagation
matrix in the nonlinear case depends on the
evolving reference trajectory. Consequently,
the propagation of an inherited error depends
on the state at which that error occurs, even
when the current VQLS residual is small.

\begin{figure}[htbp]
    \centering
    \includegraphics[width=\linewidth]
    {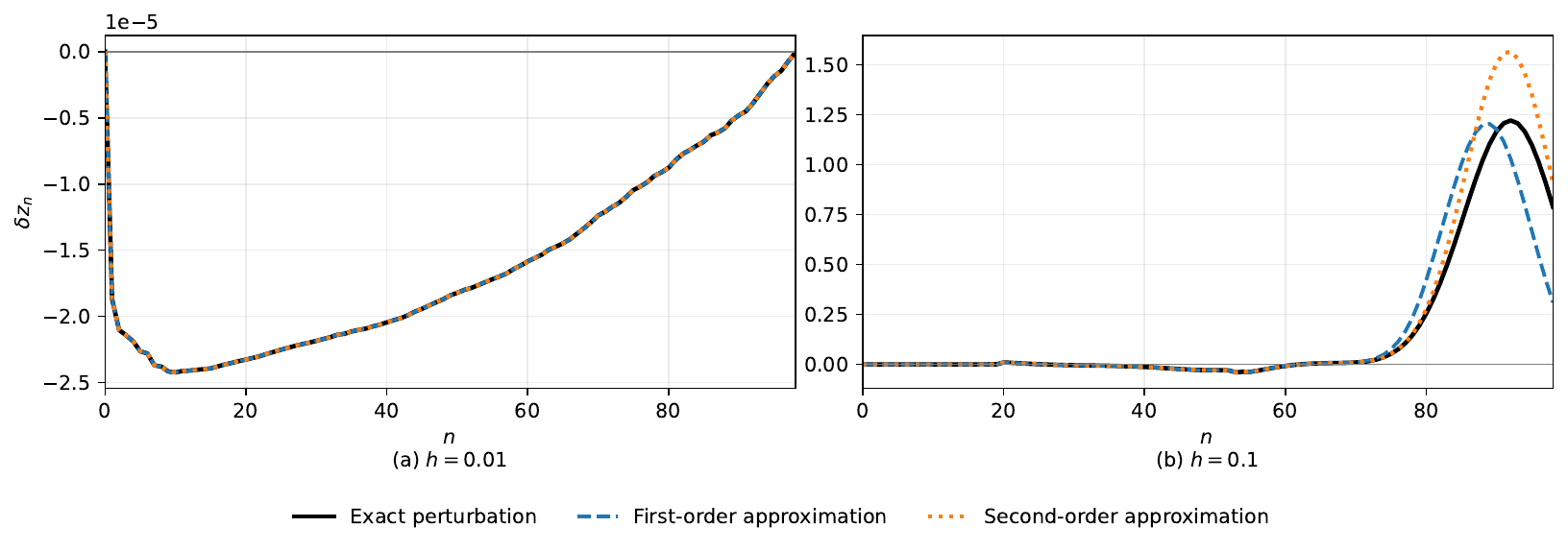}
    \caption{Exact inherited nonlinear perturbation
    $\delta z_n$ compared with its first- and
    second-order Taylor approximations for
    $\omega=1$ and $r=2$, using the local cost.
    Panel (a) corresponds to $h=0.01$, while
    panel (b) corresponds to $h=0.1$, illustrating
    the small- and large-error regimes,
    respectively.}
    \label{fig:nonlinear_rhs_perturbation}
\end{figure}

To examine the validity of the expansion in
Eq. \eqref{eq:delta_z_expansion}, we consider
two nonlinear-pendulum cases with $\omega=1$
and $r=2$, using the local cost. The exact
nonlinear perturbation is compared with its
first- and second-order approximations in
Fig. \ref{fig:nonlinear_rhs_perturbation}.
For $h=0.01$, the displacement error remains
small, and the exact perturbation is nearly
indistinguishable from its leading-order
approximation. For $h=0.1$, where substantially
larger displacement errors occur, noticeable
deviations from the leading-order approximation
are observed. 

These results show that the nonlinear
previous-step dependence can be described
accurately by a state-dependent linearized
error recurrence when the trajectory errors
are sufficiently small. For larger errors,
the full nonlinear dependence must be
retained.

%---------------------------------------------------
\subsection{Trajectory error estimation without a classical reference}
\label{sec:trajectory_error_estimate}

In the previous subsection, we used the classical Euler solution
to separate the inherited right-hand-side error from the error
introduced by the current VQLS solve. However, in a practical
application, the reference trajectory may not be available.
We now consider whether the accumulated trajectory error can be
estimated using the residual information obtained from the
individual VQLS solves.

The propagation of local numerical errors through successive
updates is a well-established problem in numerical analysis
\cite{Hairer}. A posteriori error estimation also provides
a framework for assessing numerical accuracy without requiring
the exact solution \cite{Estep}. Here, we apply related
ideas to VQLS-based time stepping, using the residuals of
successive variational linear-system solves to estimate
the accumulated error.

Let us consider the scaled phase-space vector
$\mathbf{s}_n=(x_n,y_n/\omega)^T$. The classical and VQLS
updates can be written as
\begin{equation}
    \mathbf{s}_{n+1}=F(\mathbf{s}_n),
    \qquad
    \tilde{\mathbf{s}}_{n+1}
    =F(\tilde{\mathbf{s}}_n)+\boldsymbol{\eta}_n,
    \label{eq:perturbed_update}
\end{equation}
where $F$ represents the Euler update and
$\boldsymbol{\eta}_n$ denotes the new error introduced by
the current VQLS solve in the scaled physical variables.

Using the error decomposition in Eq. \eqref{eq:onestep_identity},
let $\mathbf{u}_{n+1}^{*}$ denote the exact solution of the
linear system constructed from the previous approximate
solution,
\begin{equation}
    A_n\mathbf{u}_{n+1}^{*}=\tilde{\mathbf{b}}_n.
\end{equation}
The error introduced by the current VQLS solve is then
\begin{equation}
    \tilde{\mathbf{u}}_{n+1}-\mathbf{u}_{n+1}^{*}
    =A_n^{-1}\mathbf{r}_n.
\end{equation}
Since both solutions correspond to the same right-hand side,
this difference contains only the error introduced by the
current solve.

Extracting the physical variables from the augmented solution
vector and transforming to the scaled phase-space representation
gives
\begin{equation}
    \boldsymbol{\eta}_n
    =DPA_n^{-1}\mathbf{r}_n,
    \qquad
    D=
    \begin{pmatrix}
        1&0\\
        0&1/\omega
    \end{pmatrix},
    \label{eq:scaled_current_error}
\end{equation}
where $P$ extracts the components $x_{n+1}$ and $y_{n+1}$
from the augmented solution vector.

For the explicit Euler updates considered here, the same
quantity can also be obtained directly from the reconstructed
VQLS solutions as
\begin{equation}
    \boldsymbol{\eta}_n
    =
    \tilde{\mathbf{s}}_{n+1}
    -F(\tilde{\mathbf{s}}_n).
    \label{eq:local_update_defect}
\end{equation}
Neither expression requires the classical reference trajectory.

Defining the accumulated phase-space error as
$\mathbf{e}_n=\tilde{\mathbf{s}}_n-\mathbf{s}_n$ and
subtracting the two updates in Eq.~\eqref{eq:perturbed_update},
we obtain
\begin{equation}
    \mathbf{e}_{n+1}
    =
    F(\tilde{\mathbf{s}}_n)-F(\mathbf{s}_n)
    +\boldsymbol{\eta}_n.
\end{equation}
If the update function satisfies the Lipschitz condition
\begin{equation}
    \|F(\mathbf{s})-F(\mathbf{s}')\|_2
    \leq L\|\mathbf{s}-\mathbf{s}'\|_2,
\end{equation}
where $L$ is a Lipschitz constant, then
\begin{equation}
    \|\mathbf{e}_{n+1}\|_2
    \leq
    L\|\mathbf{e}_n\|_2+
    \|\boldsymbol{\eta}_n\|_2.
\end{equation}

For identical initial conditions, an upper bound on the
accumulated phase-space error can therefore be constructed
recursively as
\begin{equation}
    B_{n+1}=LB_n+\|\boldsymbol{\eta}_n\|_2,
    \qquad B_0=0.
    \label{eq:recursive_error_bound}
\end{equation}
Repeated application of this relation gives
\begin{equation}
    \|\mathbf{e}_n\|_2
    \leq B_n
    =
    \sum_{k=0}^{n-1}
    L^{n-1-k}\|\boldsymbol{\eta}_k\|_2.
    \label{eq:accumulated_error_bound}
\end{equation}
This expression shows that the accumulated error depends
not only on the magnitude of the individual VQLS errors,
but also on how strongly these errors are propagated through
subsequent time steps.

If only the residual norm is available, the current-step
contribution in Eq.~\eqref{eq:scaled_current_error} can
be bounded further as
\begin{equation}
    \|\boldsymbol{\eta}_n\|_2
    \leq
    \|DPA_n^{-1}\|_2\|\mathbf{r}_n\|_2.
    \label{eq:current_error_norm_bound}
\end{equation}
Thus, a bound on the accumulated error can also be constructed
from the residual norms, provided an upper bound on the
corresponding matrix norm is known.

For the linear and nonlinear pendulum systems considered here,
the global Lipschitz constants of the Euler update in the
scaled phase-space representation are
\begin{equation}
    L_L=\sqrt{1+h^2\omega^2},
    \qquad
    L_{\mathrm{NL}}=1+h\omega,
    \label{eq:pendulum_lipschitz}
\end{equation}
respectively. The derivation of these expressions is given
in Appendix~\ref{app:lipschitz}.

Figure~\ref{fig:accumulated_error_bound} compares the actual
phase-space errors with the upper bounds obtained from
Eq.~\eqref{eq:recursive_error_bound} for three representative
parameter choices. Both global and local costs are considered,
with the number of ansatz repetitions fixed at two.

\begin{figure}[htbp]
    \centering
    \includegraphics[width=\linewidth]
    {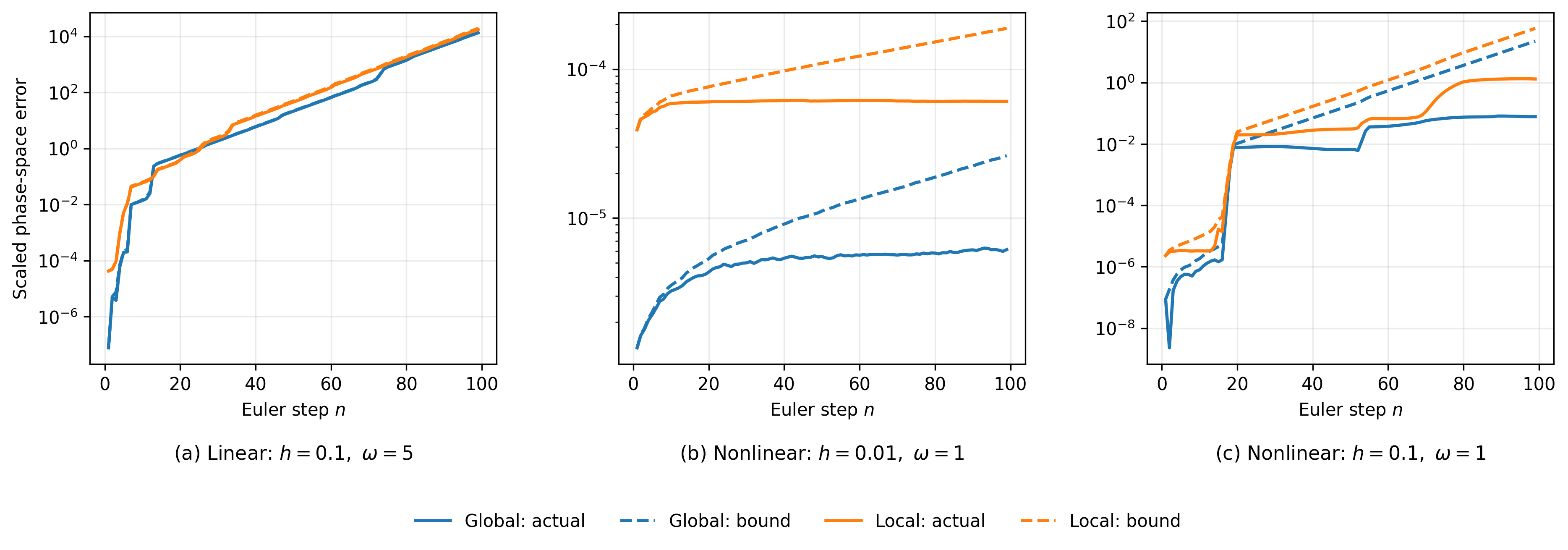}
    \caption{Actual scaled phase-space errors (solid lines)
    and their estimated upper bounds (dashed lines) obtained
    from the VQLS residual history. All cases use two ansatz
    repetitions.}
    \label{fig:accumulated_error_bound}
\end{figure}

For the linear pendulum with $h=0.1$ and $\omega=5$, the
estimated bound closely follows the actual error throughout
the evolution. At the final step, the actual phase-space
errors are approximately $1.34\times10^4$ and
$1.77\times10^4$ for the global and local costs, respectively,
while the corresponding upper bounds are $1.40\times10^4$
and $1.93\times10^4$. This agreement is consistent with our
analysis in Sec.~\ref{sec:linear_results}, where the
amplification of previous-step errors through the Euler
update was found to play an important role in the growth
of the trajectory error.

For the nonlinear pendulum with $h=0.01$ and $\omega=1$,
the estimated bounds remain within one order of magnitude
of the actual errors. However, for $h=0.1$, the bounds become
considerably larger than the actual errors. This difference
can partly be understood from the global Lipschitz constant
used in Eq.~\eqref{eq:pendulum_lipschitz}. For the nonlinear
pendulum, the largest amplification of infinitesimal
perturbations occurs near the unstable equilibrium at
$x=\pi$. The global Lipschitz constant allows for this
worst-case amplification at every time step, irrespective
of the actual trajectory. Moreover,
Eq.~\eqref{eq:accumulated_error_bound} does not account for
possible cancellations between errors introduced at
different time steps.

The bound was also verified across the full parameter scans
for both benchmark systems, with no violations observed
within numerical precision. However, the numerical results
show that the usefulness of the bound as an error estimate
depends on the numerical parameters and the structure of
the update function.

A tighter estimate for nonlinear systems may be obtained
by restricting the Lipschitz constant to a bounded region
of phase space known to contain both the exact and approximate
trajectories. In addition, for larger systems, obtaining the
residual information and the required matrix norm estimates
may itself introduce a computational overhead. Finally,
the estimated error is relative to the chosen discrete-time
update and does not include the discretization error of
the Euler method itself.

%----------------------------------------------------------
\subsection{Limitations and future work}
\label{sec:limitations_future}

All simulations in this work are noiseless. Hardware noise,
finite sampling and measurement errors are not included.
These effects could modify both the residuals of the individual
VQLS solves and the accumulated trajectory errors. The present
results should therefore be interpreted as a numerical study
of the VQLS-based time-stepping procedure rather than as a
hardware-level performance estimate.

The systems considered here are also small, requiring two
and three qubits for the linear and nonlinear pendulum,
respectively. Although these benchmarks allow us to study
error propagation in a controlled setting, the difference
in the system dimensions and optimization parameters means
that the numerical comparison does not isolate nonlinear
previous-step dependence alone. Furthermore, the classical
Euler updates for these systems are computationally inexpensive,
and the present calculations do not establish quantum advantage.

A practical limitation of the time-stepping approach is
the repeated construction of the right-hand-side state.
At each time step, the relevant components of the VQLS
solution must be reconstructed and used to construct the
next right-hand-side vector. For nonlinear systems, this
also requires the evaluation of the nonlinear terms from
the reconstructed solution. The cost of state preparation,
measurement and classical post-processing is not included
in the present numerical comparisons. This repeated
readout--re-encoding procedure remains an important
consideration in extending the method to larger systems.

The numerical calculations are restricted to forward Euler
discretization. As observed in the linear pendulum, the
amplification properties of the underlying discretization
can have a substantial effect on the accumulated VQLS error.
Furthermore, the parameter scans are performed for a fixed
number of Euler steps, so different values of $h$ correspond
to different physical evolution times. The results should
therefore not be interpreted as a fixed-time convergence
study. Extending the analysis to higher-order or
structure-preserving integration schemes would help examine
the interplay between numerical stability and VQLS error
propagation \cite{Hairer2006}.

We have also restricted the calculations to a fixed family
of hardware-efficient ansatz circuits and the COBYLA optimizer.
Although the optimized parameters from one time step are
used to initialize the subsequent optimization, some of the
more difficult cases approach the prescribed evaluation
budget. The results therefore characterize the performance
of the chosen variational and optimization settings rather
than the best accuracy attainable by VQLS. A more systematic
investigation of optimizer choice, initialization and adaptive
stopping criteria would be useful. For pendulum systems,
one could also construct physics-informed ansatze based on
the phase-space rotation of the linear oscillator or the
energy structure of the nonlinear pendulum. Such circuits
may require fewer variational parameters than generic
hardware-efficient ansatze.

The conditioning trends suggest that preconditioning or
variable scaling could also be useful. Quantum-compatible
preconditioning has been investigated for both conventional
quantum linear-system algorithms and variational solvers
\cite{precond,precond1}. For example, the scaled
phase-space variables used in the error analysis could also
be used directly in the construction of the augmented linear
system. This replaces the factor $\omega^2$ associated with
the restoring force by $\omega$, which may improve the
conditioning in large-$\omega$ regimes. However, improving
the conditioning of an individual linear system does not
necessarily remove the amplification of errors through the
underlying numerical update. The computational overhead of
implementing the transformed matrix and preparing the
transformed right-hand-side state must also be considered.

Finally, the accumulated error estimate derived in
Sec.~\ref{sec:trajectory_error_estimate} provides an upper
bound on the trajectory error relative to the chosen
discrete-time update. Its usefulness depends on the available
residual information and the tightness of the Lipschitz
constant. In particular, the global Lipschitz estimate can
become conservative for nonlinear systems. Establishing
tighter error bounds and extending the analysis to larger
systems, finite-shot measurements and noisy quantum devices
are natural directions for future work.

%---------------------------------------------------------
\section{Conclusion}
\label{sec:conclusion}

In this work, we studied the accuracy and error propagation
of VQLS-based time stepping using linear and nonlinear
pendulum systems. The numerical results show that the
trajectory accuracy depends jointly on the numerical
parameters and the variational solver settings. Neither
increasing the ansatz depth nor using the local cost function
provides a uniform improvement across the parameter regimes
considered.

The linear pendulum demonstrates that large trajectory errors
can arise from the amplification of local solve errors through
the underlying time discretization. In the nonlinear pendulum,
the propagation of inherited errors becomes state-dependent.
These observations highlight the distinction between the
conditioning of an individual linear system and the error
propagation properties of the numerical update.

We derived a one-step perturbation relation that separates
the inherited right-hand-side error from the current VQLS
error. Using this relation, we constructed an upper bound on
the accumulated trajectory error without requiring the
classical reference solution. Although the bound can become
conservative for nonlinear dynamics, it provides a means
of assessing trajectory accuracy relative to the chosen
discrete-time update.

The present study therefore suggests that the reliability
of VQLS-based time-stepping methods should be assessed by
considering both local solver accuracy and the stability
and error propagation properties of the underlying numerical
scheme.

%------------------------------------
\vspace{0.5cm}
\noindent {\textbf{Acknowledgments:}} I thank Professor Arundhati Dasgupta for carefully reading the manuscript and for her comments.

\appendix

\section{Condition numbers of the augmented linear systems}
\label{app:conditioning}

The augmented matrices introduced in Sec.~\ref{sec:systems}
have a common block structure, which allows their 2-norm
condition numbers to be expressed in terms of the singular
values of a smaller matrix. We first derive the condition
number for the general block matrix and then apply the
result to the linear and nonlinear pendulum systems.

%-------------------------------------------------
\subsection{Condition number of a general block matrix}

Consider a block matrix of the form
\begin{equation}
    A=
    \begin{pmatrix}
        I_p&0\\
        B&I_q
    \end{pmatrix},
    \qquad
    B\in\mathbb{R}^{q\times p}.
    \label{eq:general_block_matrix}
\end{equation}
The singular value decomposition of $B$ is given by
\begin{equation}
    B=U\Sigma V^T,
\end{equation}
where $U$ and $V$ are orthogonal matrices and $\Sigma$
contains the singular values of $B$.

Introducing the block-diagonal orthogonal matrix
\begin{equation}
    Q=
    \begin{pmatrix}
        V&0\\
        0&U
    \end{pmatrix},
\end{equation}
we obtain
\begin{equation}
    Q^TAQ=
    \begin{pmatrix}
        I_p&0\\
        \Sigma&I_q
    \end{pmatrix}.
\end{equation}
Since orthogonal transformations preserve singular values,
the condition number of $A$ is unchanged by this
transformation.

After a further permutation of the coordinates, the
transformed matrix can be expressed as a direct sum of
two-dimensional blocks of the form
\begin{equation}
    M_i=
    \begin{pmatrix}
        1&0\\
        s_i&1
    \end{pmatrix},
\end{equation}
where $s_i$ denotes a singular value of $B$, together with
additional identity directions if $p\neq q$.

The squared singular values of each block are the
eigenvalues of
\begin{equation}
    M_i^TM_i=
    \begin{pmatrix}
        1+s_i^2&s_i\\
        s_i&1
    \end{pmatrix}.
\end{equation}
The corresponding eigenvalues are
\begin{equation}
    \lambda_{\pm}(s_i)
    =
    \frac{
    2+s_i^2
    \pm s_i\sqrt{s_i^2+4}
    }{2}.
\end{equation}
Taking their square roots gives the singular values
\begin{equation}
    \sigma_{\pm}(s_i)
    =
    \frac{\sqrt{s_i^2+4}\pm s_i}{2}.
    \label{eq:block_singular_values}
\end{equation}
These singular values satisfy
\begin{equation}
    \sigma_+(s_i)\sigma_-(s_i)=1.
\end{equation}

Since $\sigma_+(s_i)$ increases monotonically with $s_i$,
while $\sigma_-(s_i)$ decreases monotonically, the largest
and smallest singular values of $A$ are determined by
the largest singular value of $B$, denoted by
$s_{\max}=\sigma_{\max}(B)$. Therefore,
\begin{equation}
    \kappa_2(A)
    =
    \frac{\sigma_{\max}(A)}{\sigma_{\min}(A)}
    =
    \frac{\sigma_+(s_{\max})}{\sigma_-(s_{\max})}.
\end{equation}
Using Eq.~\eqref{eq:block_singular_values}, we obtain
\begin{equation}
    \boxed{
    \kappa_2(A)
    =
    \left(
    \frac{\sqrt{s_{\max}^2+4}+s_{\max}}{2}
    \right)^2
    }.
    \label{eq:general_block_condition}
\end{equation}

Thus, the condition number of the augmented matrix
is completely determined by the largest singular value
of its off-diagonal block $B$.

%-------------------------------------------------
\subsection{Linear pendulum}

For the linear pendulum, the off-diagonal block of the
augmented matrix is
\begin{equation}
    B_L=
    \begin{pmatrix}
        -1&-h\\
        h\omega^2&-1
    \end{pmatrix}.
\end{equation}
The squared singular values of $B_L$ are obtained from
the eigenvalues of
\begin{equation}
    B_L^TB_L
    =
    \begin{pmatrix}
        1+h^2\omega^4&h(1-\omega^2)\\
        h(1-\omega^2)&1+h^2
    \end{pmatrix}.
\end{equation}
The characteristic equation is
\begin{equation}
    \lambda^2
    -
    \left[2+h^2(1+\omega^4)\right]\lambda
    +
    (1+h^2\omega^2)^2=0.
\end{equation}
The largest eigenvalue gives
\begin{equation}
    s_L^2
    =
    \frac{
    2+h^2(1+\omega^4)
    +
    \sqrt{
    h^4(\omega^4-1)^2
    +
    4h^2(1-\omega^2)^2
    }
    }{2},
    \label{eq:linear_smax}
\end{equation}
where $s_L=\sigma_{\max}(B_L)$.

Using Eq.~\eqref{eq:general_block_condition}, the
condition number of the linear pendulum matrix is
\begin{equation}
    \kappa_2(A_L)
    =
    \left(
    \frac{\sqrt{s_L^2+4}+s_L}{2}
    \right)^2.
\end{equation}

For fixed $\omega$, in the limit $h\rightarrow0$,
we have $s_L\rightarrow1$. Therefore,
\begin{equation}
    \lim_{h\rightarrow0}\kappa_2(A_L)
    =
    \left(\frac{\sqrt{5}+1}{2}\right)^2
    \approx2.618.
\end{equation}

%-------------------------------------------------
\subsection{Nonlinear pendulum}

As discussed in Sec.~\ref{sec:nonlinear_pendulum},
the nontrivial five-dimensional matrix of the nonlinear
pendulum can be brought into the block form
\begin{equation}
    \bar{A}_{\mathrm{NL}}^{(5)}
    =
    \begin{pmatrix}
        I_3&0\\
        B_{\mathrm{NL}}&I_2
    \end{pmatrix},
\end{equation}
where
\begin{equation}
    B_{\mathrm{NL}}
    =
    \begin{pmatrix}
        -1&-h&0\\
        0&-1&h\omega^2
    \end{pmatrix}.
\end{equation}
Since $B_{\mathrm{NL}}$ is a rectangular matrix, its
nonzero squared singular values can be obtained from
\begin{equation}
    B_{\mathrm{NL}}B_{\mathrm{NL}}^T
    =
    \begin{pmatrix}
        1+h^2&h\\
        h&1+h^2\omega^4
    \end{pmatrix}.
\end{equation}
The characteristic equation is
\begin{equation}
    \lambda^2
    -
    \left[2+h^2(1+\omega^4)\right]\lambda
    +
    1+h^2\omega^4+h^4\omega^4=0.
\end{equation}
The largest eigenvalue is
\begin{equation}
    s_{\mathrm{NL}}^2
    =
    \frac{
    2+h^2(1+\omega^4)
    +
    \sqrt{
    h^4(\omega^4-1)^2+4h^2
    }
    }{2},
    \label{eq:nonlinear_smax}
\end{equation}
where $s_{\mathrm{NL}}=\sigma_{\max}(B_{\mathrm{NL}})$.

The eight-dimensional matrix used in the VQLS simulations
is obtained by padding the five-dimensional matrix with
three identity directions,
\begin{equation}
    A_{\mathrm{NL}}
    =
    A_{\mathrm{NL}}^{(5)}\oplus I_3.
\end{equation}
The additional singular values introduced by this padding
are all unity. Since the nontrivial block matrix satisfies
$\sigma_{\min}\leq1\leq\sigma_{\max}$, the padding does
not change either its largest or its smallest singular
value. Therefore,
\begin{equation}
    \kappa_2(A_{\mathrm{NL}})
    =
    \kappa_2(A_{\mathrm{NL}}^{(5)})
    =
    \left(
    \frac{
    \sqrt{s_{\mathrm{NL}}^2+4}+s_{\mathrm{NL}}
    }{2}
    \right)^2.
\end{equation}

In the limit $h\rightarrow0$, for fixed $\omega$,
we have $s_{\mathrm{NL}}\rightarrow1$, giving
\begin{equation}
    \lim_{h\rightarrow0}\kappa_2(A_{\mathrm{NL}})
    =
    \left(\frac{\sqrt{5}+1}{2}\right)^2
    \approx2.618.
\end{equation}
Hence, the augmented matrices of both pendulum systems
have the same limiting condition number as $h$ approaches
zero. Their differences at finite step sizes arise from
the different structures of the off-diagonal blocks
$B_L$ and $B_{\mathrm{NL}}$.

A comparison of Eqs.~\eqref{eq:linear_smax} and
\eqref{eq:nonlinear_smax} shows that the ordering of
the two condition numbers depends on $\omega$.
For $h>0$ and $\omega>0$,
\begin{equation}
    \begin{cases}
    \kappa_2(A_L)<\kappa_2(A_{\mathrm{NL}}),
        & 0<\omega<\sqrt{2},\\
    \kappa_2(A_L)=\kappa_2(A_{\mathrm{NL}}),
        & \omega=\sqrt{2},\\
    \kappa_2(A_L)>\kappa_2(A_{\mathrm{NL}}),
        & \omega>\sqrt{2}.
    \end{cases}
\end{equation}
Thus, the nonlinear benchmark does not necessarily
lead to a more poorly conditioned linear system.
This comparison concerns the particular augmented
matrix formulations used here and does not account
for the inherited nonlinear right-hand-side errors
during the time evolution.

%--------------------------------------------------
\section{Lipschitz constants of the Euler update}
\label{app:lipschitz}

In Sec.~\ref{sec:trajectory_error_estimate}, we used the
Lipschitz constants of the Euler update to construct an upper
bound on the accumulated trajectory error\cite{Hairer,Estep}. Here, we derive
these constants for the linear and nonlinear pendulum systems.

For a continuously differentiable update function
$F:\mathbb{R}^d\rightarrow\mathbb{R}^d$ defined on a convex
domain $\mathcal{D}$, a Lipschitz constant with respect to
the Euclidean norm can be obtained as
\begin{equation}
    L=\sup_{\mathbf{s}\in\mathcal{D}}
    \|J_F(\mathbf{s})\|_2,
    \label{eq:lipschitz_jacobian}
\end{equation}
where $J_F(\mathbf{s})$ is the Jacobian of the update function.
The matrix 2-norm is given by
\begin{equation}
    \|J_F(\mathbf{s})\|_2
    =
    \sigma_{\max}(J_F)
    =
    \sqrt{\lambda_{\max}(J_F^T J_F)}.
\end{equation}

For both pendulum systems, we use the scaled phase-space
variables $\mathbf{s}=(x,p)^T$, where $p=y/\omega$.
For convenience, we define $a=h\omega$, with $h>0$ and
$\omega>0$.

%-------------------------------------------------
\subsection{Linear pendulum}

In terms of the scaled variables, the equations of motion
for the linear pendulum are
\begin{equation}
    \dot{x}=\omega p,
    \qquad
    \dot{p}=-\omega x.
\end{equation}
Using forward Euler discretization, the update function
can be written as
\begin{equation}
    F_L(\mathbf{s})
    =
    \begin{pmatrix}
        x+ap\\
        p-ax
    \end{pmatrix}.
\end{equation}
The corresponding Jacobian is
\begin{equation}
    J_L=
    \begin{pmatrix}
        1&a\\
        -a&1
    \end{pmatrix}.
\end{equation}
Since
\begin{equation}
    J_L^T J_L
    =
    \begin{pmatrix}
        1+a^2&0\\
        0&1+a^2
    \end{pmatrix},
\end{equation}
both singular values of $J_L$ are equal to
$\sqrt{1+a^2}$. The global Lipschitz constant is therefore
\begin{equation}
    L_L=\|J_L\|_2
    =\sqrt{1+h^2\omega^2}.
    \label{eq:linear_lipschitz}
\end{equation}

In fact, for any perturbation $\delta\mathbf{s}$, we have
\begin{equation}
    \|F_L(\mathbf{s}+\delta\mathbf{s})
    -F_L(\mathbf{s})\|_2
    =
    \sqrt{1+h^2\omega^2}\,
    \|\delta\mathbf{s}\|_2.
\end{equation}
Thus, the inherited phase-space error is amplified by this
factor at every Euler step in the absence of a new VQLS
error. This is the amplification factor discussed in
Sec.~\ref{sec:linear_results}.

%-------------------------------------------------
\subsection{Nonlinear pendulum}

For the nonlinear pendulum, the equations of motion in
the scaled variables are
\begin{equation}
    \dot{x}=\omega p,
    \qquad
    \dot{p}=-\omega\sin x.
\end{equation}
The forward Euler update function is
\begin{equation}
    F_{\mathrm{NL}}(\mathbf{s})
    =
    \begin{pmatrix}
        x+ap\\
        p-a\sin x
    \end{pmatrix},
\end{equation}
with the Jacobian
\begin{equation}
    J_{\mathrm{NL}}(x)
    =
    \begin{pmatrix}
        1&a\\
        -a\cos x&1
    \end{pmatrix}.
    \label{eq:nonlinear_update_jacobian}
\end{equation}
Unlike the linear case, the Jacobian depends on the
instantaneous angular displacement $x$.

To obtain its global Lipschitz constant, we write the
Jacobian as
\begin{equation}
    J_{\mathrm{NL}}(x)=I+aK(x),
    \qquad
    K(x)=
    \begin{pmatrix}
        0&1\\
        -\cos x&0
    \end{pmatrix}.
\end{equation}
Since
\begin{equation}
    K^T(x)K(x)
    =
    \begin{pmatrix}
        \cos^2 x&0\\
        0&1
    \end{pmatrix},
\end{equation}
the largest singular value of $K(x)$ is unity for all $x$.
Using the triangle inequality for the induced matrix norm,
we obtain
\begin{equation}
    \|J_{\mathrm{NL}}(x)\|_2
    \leq
    \|I\|_2+a\|K(x)\|_2
    =1+a.
    \label{eq:nonlinear_jacobian_bound}
\end{equation}

To check whether this upper bound is attained, consider
$x=\pi$, for which
\begin{equation}
    J_{\mathrm{NL}}(\pi)
    =
    \begin{pmatrix}
        1&a\\
        a&1
    \end{pmatrix}.
\end{equation}
This matrix is symmetric, with eigenvalues $1+a$ and
$1-a$. Since $a\geq 0$, its largest singular value is
$1+a$. Hence, the upper bound in
Eq.~\eqref{eq:nonlinear_jacobian_bound} is attained at
$x=\pi$, and the global Lipschitz constant over the
unrestricted phase space is
\begin{equation}
    L_{\mathrm{NL}}=1+h\omega.
    \label{eq:nonlinear_lipschitz}
\end{equation}

At the stable equilibrium $x=0$, the nonlinear Jacobian
reduces to that of the linear pendulum, whereas the global
maximum of its norm occurs at the unstable equilibrium
$x=\pi$. Therefore, the global Lipschitz constant accounts
for the strongest possible amplification of perturbations,
which need not occur along a given trajectory. This explains
why the accumulated error bound based on
Eq.~\eqref{eq:nonlinear_lipschitz} can become conservative,
as observed in Sec.~\ref{sec:trajectory_error_estimate}.

\printbibliography

\end{document}